\pdfoutput=1
\documentclass[acmtog,nonacm]{acmart}

\usepackage{booktabs}

\usepackage{graphicx}
\usepackage{amsfonts}
\usepackage{amsmath}
\usepackage{pifont}
\usepackage{booktabs}
\usepackage{xcolor}
\usepackage{multirow}
\usepackage[normalem]{ulem}
\usepackage[super]{nth}
\usepackage{cleveref}
\usepackage{colortbl}

\newif\ifdraft
 \drafttrue
\ifdraft
\newcommand{\myc}[1]{{\color{blue}\textbf{Mingyi:} #1}}
\newcommand{\xlc}[1]{{\color{magenta}\textbf{Xuelin:} #1}}
\newcommand{\tkc}[1]{{\color{cyan}\textbf{Taku:} #1}}
\newcommand{\ruic}[1]{{\color{green}\textbf{Rui:} #1}}

\else
\newcommand{\myc}[1]{}
\newcommand{\xlc}[1]{}
\newcommand{\tkc}[1]{}
\newcommand{\ruic}[1]{}

\fi

\usepackage{xspace}

\newcommand{\keep}[1]{}
\newcommand{\old}[1]{}

\usepackage{url}
\usepackage{hyperref}

\newcommand{\gen}{ \mathcal{G} }
\newcommand{\pol}{ \pi }
\newcommand{\wm}{ \mathcal{W} }
\newcommand{\simf}{ f }
\newcommand{\decoder}{ \mathcal{P} }
\newcommand{\rtrip}{ \mathcal{R} }
\newcommand{\manifold}{ \mathcal{M} }
\newcommand{\dataset}{ \Omega }

\newcommand{\pose}{ \boldsymbol{x} }
\newcommand{\gx}{ \hat{\boldsymbol{x}} }
\newcommand{\hist}{ \boldsymbol{h} }
\newcommand{\cond}{ \boldsymbol{c} }

\newcommand{\simstate}{ \boldsymbol{s} }
\newcommand{\act}{ \boldsymbol{a} }
\newcommand{\obs}{ \boldsymbol{o} }

\newcommand{\nbhist}{ K }
\newcommand{\nbfut}{ F }

\newcommand{\dist}{ d }
\newcommand{\loss}{ \mathcal{L} }
\newcommand{\lossgen}{ \loss_{\mathrm{gen}} }
\newcommand{\lossrt}{ \loss_{\mathrm{rt}} }
\newcommand{\losspull}{ \loss_{\mathrm{pull}} }
\newcommand{\lossdec}{ \loss_{\mathrm{dec}} }
\newcommand{\lossfid}{ \loss_{\mathrm{fid}} }
\newcommand{\lossphys}{ \loss_{\decoder} }

\DeclareMathOperator*{\argmin}{arg\,min}

\DeclareMathOperator*{\stopgrad}{sg}

\newcommand{\norm}[1]{\lVert #1 \rVert}

\AtBeginDocument{\counterwithout{theorem}{section}}

\usepackage[ruled]{algorithm2e}
\usepackage{subcaption}

\newcommand{\name}{PMM\xspace}

\acmJournal{TOG}

\begin{document}
\title[\name]{\name: Physicalizing the Motion Manifold through Supervised Tracking}

\author{Mingyi Shi}
\affiliation{%
  \institution{The University of Hong Kong}
  \country{Hong Kong}}
\author{Taku Komura}
\affiliation{%
  \institution{The University of Hong Kong}
  \country{Hong Kong}}

\begin{abstract}

Kinematic motion generators learn the motion manifold of captured data, yet their residual errors surface as motion that no body could perform.
Physics-based tracking executes generated motion on a simulated body, but its policy is trained on captured motion or on the output of a fixed generator, so the body's response never reaches the generator that caused it.
We present \textbf{PMM}, the first framework that trains a kinematic generator together with its tracking policy and returns this response to the generator as a first-order gradient, thereby physicalizing the motion manifold.
A tracking policy trained through a learned dynamics model of the body forms a differentiable physical decoder, and a round trip through it draws the generator toward the physical motion manifold, the motions that the body performs nearly unchanged, while the generator's own objective holds it to the data.
In the same loop, the policy practices on a generator that learns with it, so training advances both networks at once.
We characterize the optimum of the generator's objective for a given decoder as a proximal map toward the physical motion manifold and verify this characterization on a body whose executable set is known.
Drawn by the round trip, the purely kinematic generator needs less residual force than when trained on data alone, and executed by its co-trained tracker it falls an order of magnitude less often than generate-then-track on flat ground and less often on every set of rough-terrain maps.
The same loop scales to four generators on different bodies, and the trained networks form a fully neural character that runs in real time.

\end{abstract}


\begin{teaserfigure}
    \centering
     \includegraphics[width=\textwidth]{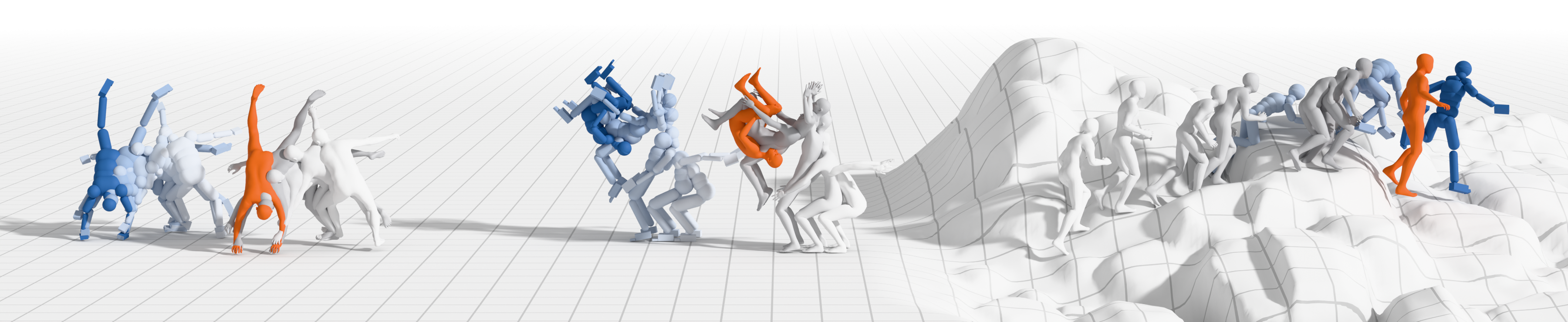}
     \caption{
       We introduce \textbf{P}hysicalizing the \textbf{M}otion \textbf{M}anifold (PMM): a framework that trains a kinematic motion generator together with a supervised tracking policy in a single training loop.
       It advances both: drawn by a round trip through the body, the generator produces motion that is physically more plausible than that of a generator trained alone, and together with the policy it executes this motion far more reliably than generate-then-track, in which the two are trained apart.
       In the end, the loop yields a lightweight controller that runs in real time without a simulator yet remains physically plausible.
       The video, code, checkpoints, and demo are available at \url{https://physicalizing.github.io/}.
     }
     \label{fig:teaser}
\end{teaserfigure}

\maketitle

\section{Introduction}
\label{sec:intro}

Data-driven kinematic generators learn the motion manifold of captured data and now synthesize character motion under an ever wider range of conditions.
Their architectures have moved from phase-functioned networks~\cite{pfnn} to diffusion models~\cite{mdm,camdm}, yet their objective has hardly changed since the first deep frameworks for motion synthesis~\cite{holdenDeepLearningFramework2016}: the generated motion should match captured motion in pose space.
Post-processing removes some remaining artifacts; inverse kinematics at predicted contacts, for instance, corrects foot sliding~\cite{kovar2002footskate,starke2019neural}.

However, no network reproduces its data exactly. Its residual errors surface as motion that no body could perform: feet slide during contact, bodies float or sink, and momentum changes faster than gravity and friction allow, as when a sprint ends within a single step.
Each pose can look natural while the motion as a whole is impossible.
These artifacts are not inherited from the data, because apart from capture and retargeting error, every captured clip records motion that a real body performed.
The pose objective is blind to this property: measuring distance in pose space, it cannot distinguish an error that a body could absorb from one that no body could perform.
Losses can keep the feet still during contact~\cite{mdm,tripathi2024humos} or penalize floating and penetration, but each names one symptom in advance and penalizes it in isolation.

A simulated body performs only the motion that gravity, contact, and its actuators allow, yet a tracking policy cannot repair its input: where the generated motion asks for what the body cannot do, the body lags behind it or falls.
Learned dynamics models let tracking policies be trained through a differentiable stand-in for the simulator~\cite{fussell2021supertrack,liao2026supermimic}, and general policies follow large motion databases~\cite{Luo2023PerpetualHC,luo2026sonic}.
In the common pairing, which we call \emph{generate-then-track}, such a policy is trained on captured motion and meets generated motion only at run time, where errors no captured corpus covers surface as lag or falls.
A policy can instead practice on the output of a fixed generator~\cite{park2019learning,bergamin2019drecon,tevet2025closd}, yet it then absorbs errors the generator will never correct.
Post-training fine-tunes a pre-trained generator on what a tracking policy makes of its samples~\cite{li2025morph,serifi2024robotmdm,zhang2026physmodpo}, but this verdict reaches the generator as data, a preference, or a learned score, never as a first-order gradient.
In published systems, wherever a tracking policy executes the motion of a kinematic motion generator, the two networks are trained apart.

We close this loop in training and thereby physicalize the motion manifold.
A simulated body supplies what Holden et al.~\shortcite{holdenLearningMotionManifolds2015} found their motion manifold to lack: it constrains ground contact, bone lengths, and the motion as a whole.
A tracking policy drives the body along a motion, and the motions that this round trip returns nearly unchanged form the physical motion manifold.
Since captured motion lies on it up to its own round-trip error, it is the regularizer that kinematic generation has lacked: it tolerates the errors that a body absorbs and steers the rest toward performable motion.
Defined through the policy, it moves as both networks train: the generator is drawn toward it, and the policy extends it over the generator's motion.
For a given decoder, with its policy and learned dynamics held fixed, the optimum of the generator's objective is a proximal map toward this manifold that moves generated motion only as far as the round trip demands, a characterization we derive and verify on a body whose executable set is known (Section~\ref{sec:analysis}).

We call this framework \name (\textbf{P}hysicalizing the \textbf{M}otion \textbf{M}anifold).
It trains a kinematic generator together with a tracking policy and a learned dynamics model of the body in a single loop, from scratch or from a pre-trained generator, and we call its training procedure \emph{closed-loop training}.
As in supervised tracking~\cite{fussell2021supertrack,liao2026supermimic}, the policy learns by backpropagation through the learned dynamics rather than by reinforcement learning.
Each iteration simulates thousands of characters, fits the dynamics to their transitions, improves the policy through the dynamics, and trains the generator through both.
We call the policy the tracker; together with the learned dynamics, it forms a differentiable physical decoder that learns alongside the generator.
Through this decoder, the body's response reaches a kinematic generator as a first-order gradient from a tracker that trains with it, for the first time and without a differentiable simulator.

A round trip through the decoder scores the generator's motion against its execution, and physical histories, a simulator analogue of scheduled sampling, let the generator continue from states that the body has performed and sustain the energy and variety of its motion.
The generator stays purely kinematic yet becomes physically more plausible than direct generation, its counterpart trained without the body: it needs less residual force, the part of its change of momentum that gravity and ground contact cannot supply, and no artifact needs a loss of its own.
Physics brought in through output losses, kinematic repair, or further training does not reproduce this gain, and projection during sampling does not close the gap in execution.

The tracker gains from the same loop.
Rather than on the output of a fixed generator~\cite{tevet2025closd}, our tracker practices on the motion of a generator that trains with it, and the body's response reaches that generator as a gradient through the shared learned dynamics.
It therefore executes its generator's motion with fewer falls than the trackers trained apart execute theirs: on flat ground, our character falls an order of magnitude less often than generate-then-track, and on rough terrain, held-out test-set maps included, it falls less often on every set of maps than both generate-then-track and the system whose tracker practiced on a frozen generator.

Interactive locomotion and rough terrain establish the advantage of \name: the complete system is compared with other complete systems, and its generator alone and its tracker then face their own baselines, judged by inverse dynamics and by an independent tracking policy.
The applications then test how far the loop scales: motion in-betweening on 257 hours of captured motion, speech-driven gesture, music-driven dance, and swimming with a musculoskeletal body carry it to other generators, conditions, and bodies, and mark the bounds of physicalization.
With its decoder running on learned dynamics, the generator forms a fully neural character that runs in real time without a simulator.

Overall, our contributions are:
\begin{itemize}
\item \textbf{Closed-loop training of generator and tracker.} A framework that trains kinematic generator with its tracker, returns the body's response as a gradient through a learned physical decoder, and characterizes its optimum mathematically.
\item \textbf{A physicalized kinematic generator.} The generator stays purely kinematic yet needs less residual force than direct generation, a gain that output losses, kinematic repair, and further training do not reproduce.
\item \textbf{A tracker that grows with its generator.} Practicing on a generator that adapts to it, our tracker falls an order of magnitude less often than generate-then-track and less often than trackers trained apart on every set of terrain maps.
\item \textbf{Scalability and bounds.} One loop scales to different bodies, generators and various tasks. We further verify the mechanism underlying the framework and delineate the scope within which it applies.
\end{itemize}

\section{Related Work}
\label{sec:related}

We review the data-driven kinematic generators that our method trains, then work that treats physics as a stage after kinematic motion, and work that trains a model through the process that realizes its output.

\subsection{Data-Driven Kinematic Motion Generation}
\label{sec:related:kinematic}

Motion graphs and motion matching~\cite{kovarMotionGraphs2002,MotionMatch} assemble new motion from captured clips without modeling the forces that produce it, and learned methods replace the retrieval with a network.
Holden et al.~\shortcite{holdenLearningMotionManifolds2015} observed that valid motion occupies a small subspace of all pose sequences, the motion manifold, and learned it with a convolutional autoencoder whose round trip projects corrupt motion onto it.
They then trained a control network through the fixed decoder of this manifold~\cite{holdenDeepLearningFramework2016} and imposed constraints such as fixed foot positions after generation, by optimization in the manifold's hidden space.

Phase-functioned, mixture-of-experts, and phase-manifold networks regress the next pose for real-time control~\cite{pfnn,zhang2018mode,starke2019neural,starke2020local,starke2022deepphase}, with inverse kinematics at contacts removing foot sliding~\cite{pfnn}, and learned motion matching compresses retrieval into networks~\cite{holden2020learned}.
Generative models capture the variation that regressors average away, with variational autoencoders~\cite{ling2020character}, normalizing flows~\cite{henter2020moglow}, and diffusion models~\cite{mdm,zhang2022motiondiffuse}, whose latent and few-step variants~\cite{chen2023executing,dai2024motionlcm} and autoregressive forms~\cite{camdm,amdm} run at interactive rates.
Scheduled sampling~\cite{bengio2015scheduled} and DAgger~\cite{ross2011dagger} train a model on the inputs it reaches, and DART carries this idea to motion by rolling out its own history in training~\cite{Zhao:DartControl:2025}.
The conditions have multiplied with the networks, from text~\cite{petrovich2022temos,humanml3d,tevet2022motionclip,mdm,zhang2022motiondiffuse,zhang2023t2mgpt,jiang2023motiongpt,guo2024momask} to keyframes~\cite{harveyRobustMotionInbetweening2020,oreshkin2024deltainterpolator,qin2022twostage,cohan24between}, speech~\cite{liu2022beat,liu2024emage,ao2023gesturediffuclip,shi2024takes}, and music~\cite{Li_2021_ICCV,siyao2022bailando,tseng2023edge,alexanderson2023listen}, and large generators combine text with keyframe and path constraints~\cite{Kimodo2026}.

Across these changes, the generator is still trained to reproduce captured poses and so learns the motion manifold of its data.
Our framework applies to any generator whose output is differentiable in its parameters.

\subsection{Physics on Kinematic Motion}
\label{sec:related:physics}

Physics-based animation has mostly treated physics as a stage after kinematic motion.

\paragraph{Imitation and generative control}
Tracking captured motion with a simulated character has a long history~\cite{zordan2002motion,sok2007simulating,liu2010sampling,lee2010data}.
DeepMimic~\cite{peng2018deepmimic} made imitation a general recipe of deep reinforcement learning, which at scale yields universal tracking policies for characters and humanoid robots~\cite{won2020scalable,Luo2023PerpetualHC,luo2026sonic}, and supervised tracking through learned dynamics~\cite{fussell2021supertrack,liao2026supermimic}, the recipe of our physical decoder, trains such policies without reinforcement learning. Residual force control adds a non-physical wrench to imitate motion beyond the body's means~\cite{yuan2020residual}, a wrench that we instead measure.
Generation entered this line inside the controller, as hierarchical planners of steps or motions~\cite{peng2017deeploco,wang2020unicon}, adversarial motion priors~\cite{peng2021amp}, latent skill spaces~\cite{peng2022ase,luo2024pulse,yao2022controlvae,yao24moconvq,won2022physics}, policies conditioned on masked targets~\cite{tessler2024maskedmimic} or language~\cite{juravsky2024superpadl}, and diffusion over states, actions, or latents trained on tracker rollouts~\cite{truong2024pdp,huang2025diffusecloc,wu2025uniphys,liao2026beyondmimic}.
Muscle-actuated bodies~\cite{lee2019scalable,feng2023musclevae}, swimmers~\cite{si2014swimming}, and characters that follow sparse keyframes~\cite{gopinath2022inbetweening,li2022skeleton2humanoid} are controlled in the same spirit.

\paragraph{Physics on generated motion}
Dynamics filters and physical touch-up have long made kinematic motion feasible after the fact~\cite{yamane2003dynamics,shin2003physical}, and DROP drives a motion prior with projective dynamics~\cite{jiang2023drop}.
Kinematic generators check artifacts with geometric losses~\cite{shiMotioNet3DHuman2020, mdm} or with differentiable penetration, floating, sliding, and stability terms~\cite{tripathi2024humos}, or optimize their sampling noise against kinematic and inverse-dynamics constraints~\cite{stolzle2026physiblemdm}; PhysDiff~\cite{yuan2023physdiff} projects diffusion samples onto the motion that a tracking policy achieves in simulation, and POMP couples kinematic diffusion with simulated dynamics autoregressively~\cite{ji2025pomp}.
Generate-then-track systems execute a kinematic generator with a tracking policy that is trained on captured motion and meets generated motion only at run time~\cite{Luo2023PerpetualHC,ren2023insactor,tao2026heracles,luo2026sonic,wang2026motionbricks}, and Trace and Pace pairs a path planner with a controller that follows its paths~\cite{rempeluo2023tracepace}.
Other policies practice on the output of a fixed generator, as predict-and-simulate policies do with a recurrent motion predictor~\cite{park2019learning}, DReCon with motion matching in the loop, and CLoSD with its planner fixed~\cite{bergamin2019drecon,tevet2025closd}.
The round trip also filters data~\cite{he2024h2o,luo2024pulse} and defines a fidelity metric~\cite{zhao2025ppmotion}.
Physics also reaches generative models as data, as motion corrected by simulation~\cite{xie2021physics,zhang2023tennis} or by an imitation policy in a self-consuming loop~\cite{gillman2024self}.
Post-training returns feedback to a pre-trained generator as kinematic plausibility rewards~\cite{han2025reindiffuse}, as data replayed through a fixed tracking policy~\cite{watanabe2025simdiff}, as motion refined by an imitator in Morph~\cite{li2025morph} and PARC~\cite{xu2025parc}, as simulation rollouts that fine-tune a text-to-motion generator in RoboForge~\cite{yuan2026roboforge}, as a differentiable critic of a fixed tracker's return in RobotMDM~\cite{serifi2024robotmdm}, and as preferences~\cite{zhang2026physmodpo} or rewards~\cite{yue2026rl,ling2026gentrack} from executing its motion.

None of these trains the generator through the round trip.
Trackers and generative controllers produce simulated motion, PhysDiff~\cite{yuan2023physdiff} and Morph~\cite{li2025morph} need a simulator at run time, artifact losses see no body, and where a body reaches the generator's training, it arrives after pre-training from a tracker fixed or retrained between rounds.
The closest are RobotMDM~\cite{serifi2024robotmdm}, whose critic predicts a score rather than the performed motion and does not see the state, and ControlVAE~\cite{yao2022controlvae}, which reads its objective as an autoencoder whose decoder is the policy together with the physics and trains through learned dynamics in one stage, but generates in the controller's latent space.

\subsection{Learning Through Simulation}
\label{sec:related:simulation}

A model can be trained through the process that realizes its output, so that its loss is measured on what the process produces.
Differentiable simulators carry the loss through the process for tracking policies~\cite{ren2023diffmimic} and corrections to PDE solvers~\cite{um2020solver}, whereas physics-informed networks write the governing equations as losses~\cite{raissi2019pinn,karniadakis2021piml}.
DynaFlow embeds a differentiable simulator in a flow-matching model whose outputs are actions, which the simulator maps to feasible states~\cite{lee2026dynaflow}; our generator instead outputs kinematic motion, so existing kinematic generators enter the loop unchanged, and a learned decoder takes the place of the differentiable simulator.
Reward fine-tuning of image diffusion backpropagates a differentiable reward through the last sampling steps~\cite{clark2024draft}; our reward is a physical decoder that learns with the generator.
Concurrent work aligns a diffusion interaction generator with preference pairs scored in simulation while fine-tuning its tracker in alternation~\cite{chen2026dight}, and trains the action head of a vision-language-action model through a learned world model and a frozen whole-body controller~\cite{wu2026diffgr00t}; in \name, the gradient reaches the generator through a tracker that trains with it.
A learned iterative cloth solver likewise takes the incremental potential of implicit Euler as its loss, with no teacher solver or simulation data~\cite{zhou2026nedo}.
Where the process cannot be differentiated, a learned dynamics model, commonly called a world model~\cite{ha2018worldmodels}, stands in for it, and model-based reinforcement learning improves a policy on its imagined rollouts~\cite{sutton1991dyna,hafner2020dreamer,hafner2025dreamerv3}.
SuperTrack trains a tracking policy through a learned world model~\cite{fussell2021supertrack}, ControlVAE and MoConVQ train generative controllers through one~\cite{yao2022controlvae,yao24moconvq}, kinematic models for pose estimation have been trained with a simulated character in the loop~\cite{luo2021kinpoly,yuan2021simpoe}, motion capture optimizes or differentiates through the dynamics of the body or learns physical and generative priors~\cite{shimadaPhysCapPhysicallyPlausible2020,Shimada21phy,gartner2022differentiable,rempe2021humor,zhang2024physpt}, and trajectories and a neural policy have been optimized jointly, each drawn toward the other~\cite{mordatch2014combining,mordatch2015interactive}.
A Dyna-style loop on GPU-parallel simulation~\cite{mujocowarp2025} trains one deterministic world model together with a whole-body tracking policy~\cite{liao2026supermimic}, and our physical decoder is learned similarly.
We extend its gradient path from the reference that the policy tracks to the kinematic generator that produces it, and train the generator through the resulting round trip, alongside the policy and the learned dynamics.
Learned models also replace the simulator at inference, as SuperTrack notes its world model could, in subspace neural physics~\cite{holden2019subspace}, and in neural simulators of robots and humanoids~\cite{xu2025nerd,hao2025mosim}; our generator, policy, and learned dynamics likewise form a fully neural character.

\section{Preliminaries}
\label{sec:prelim}
\label{sec:formulation}

We state the two objectives that our training combines, the pose objective of kinematic generation and the imitation objective of physics-based animation, and then define the physical decoder and the physical motion manifold.

\paragraph{Motion and generator}
A kinematic frame $\pose_t$ holds the root position and orientation and the local rotation of every joint, as in motion data.
A simulation state $\simstate_t$ holds the generalized positions and velocities of a rigid-body model of the same character.
A frame converts to a simulation state by forward kinematics and finite differences, and a state converts back to a frame, written $\pose(\simstate)$.
A conditional generator $\gen_\theta$ outputs the next $\nbfut$ frames of kinematic motion from the last $\nbhist$ frames $\hist_t = \pose_{t-\nbhist+1:t}$ and a task condition $\cond_t$,
\begin{equation}
\gx_{t+1:t+\nbfut} \sim \gen_\theta(\,\cdot \mid \hist_t, \cond_t).
\end{equation}
Our two core tasks use generators of two kinds, an autoregressive diffusion model and PFNN's phase-functioned network~\cite{pfnn}, which regresses each next frame directly.
During training of the diffusion model, a captured future $\pose^*$ is noised to a random diffusion step $\tau$, giving $\pose_\tau$, and the denoiser estimates the clean motion in one network evaluation,
\begin{equation}
\gx_0 = \gen_\theta(\pose_\tau, \tau;\, \hist, \cond).
\label{eq:denoise}
\end{equation}
At run time, motion is sampled by iterating the denoiser, starting from noise; for the phase-functioned network, $\gx_0$ is its output.

\paragraph{The pose objective}
Data-driven generators are trained on windows $(\hist, \cond, \pose^*)$ of captured motion $\dataset$ to reproduce the captured future,
\begin{equation}
\min_\theta \; \mathbb{E}_{(\hist,\cond,\pose^*)\sim\dataset,\,\tau} \; \ell_{\mathrm{pose}}\big(\gx_0,\, \pose^*\big),
\label{eq:pose}
\end{equation}
where $\ell_{\mathrm{pose}}$ is a denoising loss, often extended with geometric terms on contacts and velocities~\cite{mdm}.
A generator trained this way learns the motion manifold of its data~\cite{holdenLearningMotionManifolds2015}: its output resembles captured motion.
Both the input and the target of Equation~\eqref{eq:pose} are captured poses, and nothing in it refers to a body.

\begin{figure*}[t]
\centering
\includegraphics[width=\textwidth]{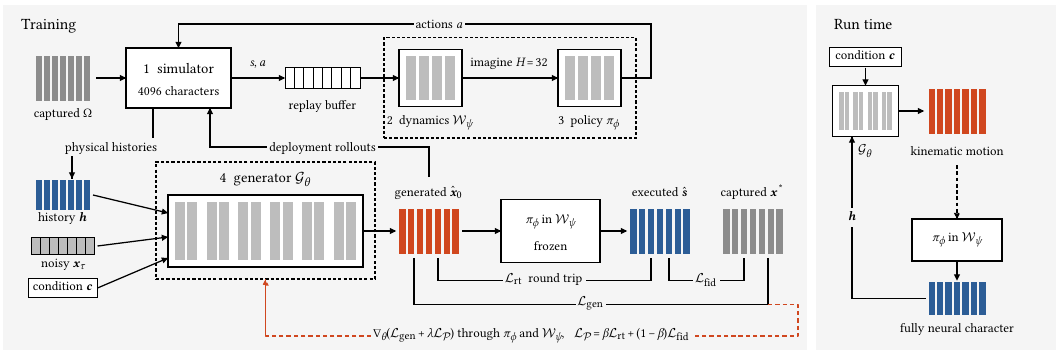}
\caption{Overview.
Left: the training loop, drawn for locomotion trained from random initialization, which collects experience in simulation, fits the learned dynamics, improves the policy through it, and trains the generator through the physical decoder.
Right: at run time, the generator runs alone or with the physical decoder as a fully neural character, without a simulator.
Generated kinematic motion is shown in warm colors, motion performed by the body in blue, and captured motion in gray.
}
\label{fig:overview}
\end{figure*}

\paragraph{The imitation objective}
Physics-based animation trains a policy $\pol_\phi$ that observes the simulation state and a reference motion $\pose^{\mathrm{ref}}$ and outputs actuator targets.
The simulator advances the state, $\simstate_{k+1} = \simf(\simstate_k, \act_k)$ with $\act_k = \pol_\phi(\obs(\simstate_k, \pose^{\mathrm{ref}}))$, and the policy maximizes the return of a reward that compares the performed state with the reference,
\begin{equation}
\max_\phi \; \mathbb{E}\, \sum_{k} \gamma^k\, r\big(\simstate_k,\, \pose^{\mathrm{ref}}_k\big),
\label{eq:imitation}
\end{equation}
with a discount factor $\gamma$.
The reward is typically a kernel on body positions, orientations, and velocities.
The reference is given, and the objective trains the policy.

\paragraph{The physical decoder}
A policy trained with Equation~\eqref{eq:imitation}, together with the simulated body, maps a kinematic motion to the motion the body performs.
We call this map the \emph{physical decoder},
\begin{equation}
\decoder(\gx;\, \simstate) = \simstate_{1:N},
\label{eq:decoder}
\end{equation}
the states that the body reaches over $N$ control steps when the decoder executes $\gx$ from the state $\simstate$ at its first frame.
For a generator, $\simstate$ is the state at the last history frame: the state the body has reached in simulation, or one converted from a kinematic history.
The \emph{round trip} $\rtrip(\gx) = \pose(\decoder(\gx;\simstate))$ maps a kinematic motion to the kinematic motion that the body performs.
We learn the decoder from simulation, and a learned dynamics model of the body then stands in for the simulator, both where the decoder must be differentiated in training and where it executes motion at run time.

\paragraph{The physical motion manifold}
For a distance $\dist$ between motions, we call a motion performable by the body and its decoder if the round trip returns it nearly unchanged, $\dist(\rtrip(\pose), \pose) \le \varepsilon$, and we call the set $\manifold_\decoder$ of such motions the \emph{physical motion manifold}.\footnote{Following Holden et al., we use \emph{manifold} for the small subset of valid motions within the space of pose sequences; with contacts and joint and torque limits, this set is not a smooth manifold in the sense of differential geometry.}
Holden et al.~\shortcite{holdenLearningMotionManifolds2015} learned the motion manifold as the range of an encode-decode round trip trained on data; the physical motion manifold is instead the set of approximate fixed points of a round trip through the body.
Given the initial state $\simstate$, the body, and the tracking policy, a small round-trip error in simulation means that an executable motion lies close to $\pose$, the one the body has just performed: $\dist(\rtrip(\pose), \pose)$ bounds from above the distance from $\pose$ to the motions the body can perform from $\simstate$, and a stronger decoder tightens this bound.
The implication runs one way: a large round-trip error may reflect a failure of the decoder, so $\manifold_\decoder$ depends on the decoder and need not contain every motion the body could perform, and we calibrate the training objective on the round-trip error of the captured data.
In training, the round trip runs through the learned dynamics, which approximates the simulator, and the generator approaches the physical motion manifold as it trains; we therefore execute the generator's motion in MuJoCo as well and judge its kinematic output with a tracking policy not used in training and with the residual forces of inverse dynamics.

\section{Closed-Loop Training}
\label{sec:framework}

Training repeats four steps in one loop (Figure~\ref{fig:overview}), from random or pre-trained initialization.
Thousands of simulated characters collect experience, executing captured clips and, in deployment rollouts, the generator's motion.
A learned dynamics model of the body is fitted to the collected transitions, and the decoder's policy is improved by backpropagating the imitation objective through it.
The generator is trained with its pose objective and through the physical decoder, with the learned dynamics in place of the simulator.
At run time, the generator runs alone as a kinematic model or with the physical decoder as a fully neural character, and neither use needs a simulator.

\subsection{Simulated characters from data}
\label{sec:framework:character}

Kinematic motion carries no physics, so each kinematic character needs a simulated counterpart built from its own data.
This counterpart is a rigid-body model of the performer that follows the kinematic character, as in SuperTrack~\cite{fussell2021supertrack}; through the round trip it determines what the physical motion manifold contains.
It must share the skeleton of the data, so that frames and states convert into each other exactly, and it must be able to perform the captured motion.
We therefore build it from the motion data, without manual tuning, so that the dataset defines the body.

\begin{figure}[t]
\centering
\includegraphics[width=\linewidth]{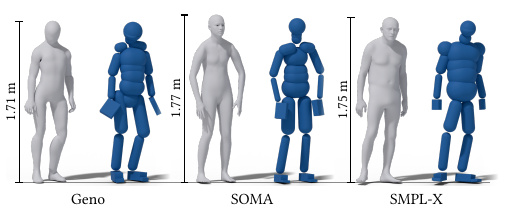}
\caption{Simulated characters built from motion data: the skinned character of each dataset (light gray), with its height marked, and its rigid-body counterpart (steel blue), in a standing frame from the data, all at one scale. Geno, built from LAFAN1 and Motorica, has 24 bodies, 57 and 60 actions for the two datasets, and a mass of 65.5\,kg; SOMA (BONES-SEED) has 23 bodies, 66 actions, and 70.7\,kg; SMPL-X (BEAT2) has 22 bodies, 63 actions, and 77.4\,kg. \emph{Actions} are the independent hinges that the physical decoder commands after tying.}
\label{fig:characters}
\end{figure}

One rigid body per skeletal joint carries collision capsules and boxes fitted to the skinned mesh and a share of the total mass given by anthropometric fractions~\cite{deleva1996adjustments}.
Every joint but the root has three hinges, whose ranges span the 0.05th to 99.95th percentiles of the training data, widened by $10^\circ$.
The ground height is calibrated per clip from contact frames, and hinges that move in fixed proportion throughout a dataset are tied, so that the decoder commands only independent hinges.
Figure~\ref{fig:characters} shows the resulting characters, and the supplementary material lists their statistics.

\subsection{Tracking through learned dynamics}
\label{sec:framework:decoder}

The physical decoder is a control policy $\pol_\phi$ together with the simulated body that it drives toward its kinematic input; physics-based animation calls such a policy a tracking controller.
A learned dynamics model $\wm_\psi$ of the body, a world model, stands in for the simulator wherever the decoder must be differentiated in training, and it remains the decoder's body at run time.
Both networks are learned from simulation: thousands of characters are simulated in parallel on the GPU with MuJoCo Warp~\cite{mujocowarp2025}, their transitions train the dynamics model, and the policy is optimized through it.

\paragraph{Policy}
The policy runs at 60\,Hz, observes the recent states of the body together with the next ten frames of its kinematic input, and outputs PD setpoints for the independent hinges.
Its reward is the imitation reward of Equation~\eqref{eq:imitation}, and the supplementary material details its observation, reward, and termination.

\paragraph{Learned dynamics}
The dynamics model $\wm_\psi$ is a deterministic network that predicts the next state from the current state and action.
It is trained on multi-step windows from a replay buffer, rolling out its own predictions under the logged actions.
As in supervised tracking~\cite{fussell2021supertrack}, the policy is optimized by backpropagating through $\wm_\psi$ over an imagined horizon of $H=32$ steps,
\begin{equation}
J(\phi) = \sum_{k=0}^{H-1} \gamma^k c_k\, r(\hat\simstate_k, \pose^{\mathrm{ref}}_k) + \gamma^H c_H V(\hat\simstate_H),
\label{eq:imagined}
\end{equation}
where $\hat\simstate$ are imagined states, $c_k$ is a soft survival weight that makes termination differentiable, and $V$ is a learned critic.
We write $\hat\decoder_{\phi,\psi}$ for the decoder evaluated with $\wm_\psi$ in place of the simulator; it also executes the motion at run time.
Simulated characters built from motion data need a few changes to this recipe in the form that SuperMimic~\cite{liao2026supermimic} designed for humanoid robots; the supplementary material describes them.

\subsection{Kinematic generator}
\label{sec:framework:generator}

Closed-loop training asks only that the generator's output be differentiable in its parameters, whatever its architecture.
We exemplify the framework with an autoregressive diffusion model in pose space, following CAMDM~\cite{camdm}, and on rough terrain with PFNN's phase-functioned network, whose round trip runs through its own frame-by-frame rollout.
The diffusion model samples frames at 30\,fps, each holding the 6D rotation~\cite{zhou2019continuity} of every joint and the root position relative to the last history frame, which we call the \emph{pivot}.
From $\nbhist=10$ history frames, a transformer encoder denoises $\nbfut=45$ future frames, that is, 1.5\,s, in four DDPM steps~\cite{ddpm_ho}, predicting the clean window $\gx_0$ directly.
Frame-aligned conditions, such as speech features, are embedded and added to the token of their frame, and sparse ones, such as trajectory samples or a target keyframe, enter as additional tokens.
When a task has a natural analytic baseline, a generator can predict a residual to it, as our in-betweening generator does with the interpolation between the pivot and the target (Section~\ref{sec:app:between}).

Our baseline throughout is \emph{direct generation}, the standard way of training a kinematic generator: its generator $\gen_{\mathrm{kin}}$ shares the architecture, data, pose objective, and inference settings of ours but is trained on captured histories alone, without the simulated body or the physical decoder, and its motion is shown as it is.

\subsection{Training the generator through the physics}
\label{sec:framework:through}

\begin{figure}[t]
\centering
\includegraphics[width=\linewidth]{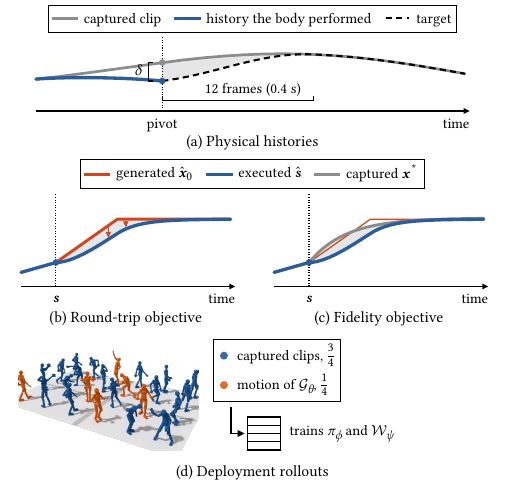}
\caption{The four couplings between the generator and the physical decoder.
(a)~Physical histories: a window whose history the body has performed, with its captured future shifted to start at the simulated pivot and blended back into the data.
(b)~Round-trip objective: the generated motion is executed by the decoder inside the learned dynamics and scored against itself ($\lossrt$, shaded).
(c)~Fidelity objective: the same execution is scored against the captured future ($\lossfid$, shaded).
(d)~Deployment rollouts: the decoder executes the generator's motion as it would at run time.}
\label{fig:signals}
\end{figure}

The generator is trained with the pose objective and two objectives computed through the physical decoder,
\begin{equation}
\loss(\theta) = \lossgen + \lambda\, \lossphys,
\qquad
\lossphys = \beta\, \lossrt + (1-\beta)\, \lossfid.
\label{eq:ours}
\end{equation}
The pose objective $\lossgen$ is Equation~\eqref{eq:pose} applied to a mixture of captured histories and physical histories, and it keeps the generator near the motion manifold of its data.
The round-trip objective $\lossrt$ compares the generated motion with what the decoder makes of it, and it moves the generator toward the physical motion manifold.
The fidelity objective $\lossfid$ compares the motion the body performs with the captured future.
The share $\beta$ sets the balance between the two and can differ per task; on locomotion $\beta=1$, so only the round trip is used.
The weight $\lambda$ is set from a target ratio of gradient norms~\cite{esser2021taming}, and conflicting gradients of $\lossphys$ are projected~\cite{yu2020pcgrad}, so that the physical objectives do not oppose the gradient of the pose objective.
Deployment rollouts, finally, train the decoder on the generator's motion.
Figure~\ref{fig:signals} illustrates these four couplings.
Each instance uses the couplings that its generator and condition admit (supplementary material).

\paragraph{Continuing from physical histories}
A quarter of every generator batch uses windows whose history the body has performed.
We draw $\nbhist$ consecutive states of a character that the decoder is driving along a captured clip from the replay buffer, convert them to kinematic frames, and pair them with the clip's captured future and condition.
When the generator's motion is executed, these are the histories it receives; when it is not, they are the kind of history that its own output should resemble if it stays close to the physical motion manifold.
Physical histories are thus a simulator analogue of scheduled sampling~\cite{bengio2015scheduled} and DAgger~\cite{ross2011dagger}, akin to the kinematic policies of pose estimation that continue from simulated states~\cite{luo2021kinpoly,yuan2021simpoe}.
Since the simulated pivot differs from the captured one by the decoder's error, we \emph{inertialize} the captured future~\cite{bollo2018inertialization} so that it does not ask the generator to jump: the horizontal offset of the root is kept, and the remaining offset decays to zero over 0.4\,s.
The condition is expressed relative to the clip's own pivot, as at run time, so the lag stays in the history and the target rather than in the condition.
These windows form $\dataset_{\mathrm{sim}}$, and each provides the replay state $\simstate$ at its pivot, from which the decoder executes the generated motion.

\paragraph{What is decoded}
For a window with a physical history, the round trip decodes a full sample of the generator, whose four denoising steps are cheap to run, and is differentiated through the last step only, as DRaFT truncates backpropagation through the sampler~\cite{clark2024draft}.
The output $\gx_0$ of this step is converted to a 60\,Hz reference by interpolation and finite differences, and the decoder executes it from $\simstate$ for $H_g=20$ steps (0.33\,s) inside the learned dynamics, giving the states $\hat\simstate_k = \hat\decoder_{\phi,\psi}(\gx_0;\simstate)_k$; since the policy reads its input ten steps ahead, these steps use the first half second of the generated motion.
Geometric losses in diffusion training instead decode the one-step estimate $\gx_0$ of the noised captured future~\cite{mdm}, at the cost of one network evaluation, but at large diffusion steps this estimate is close to a conditional mean, in which alternative footfalls average into sliding, and making that mean performable would change the sampler rather than the samples; PhysDiff likewise preferred projection at late diffusion steps~\cite{yuan2023physdiff}.

\paragraph{Round-trip objective}
The round-trip objective scores the executed states against the generated motion itself.
It is the imagined imitation objective of the decoder, with the generated motion as both the reference and the target, and with the generator's parameters rather than the policy's as the variables,
\begin{equation}
\lossrt = -\frac{1}{H_g\, r_{\max}} \sum_{k=0}^{H_g-1} \gamma^k c_k\, r\big(\hat\simstate_k,\, \gx_{0,k}\big),
\label{eq:rt}
\end{equation}
where $r_{\max}$ is the largest reward of a single step and $c_k$ is its soft survival weight.
Both arguments of the reward depend on $\theta$, so the gradient of $\lossrt$ has two parts.
With a stop-gradient $\stopgrad$, they are the gradients of
\begin{align}
\losspull &= -\tfrac{1}{H_g r_{\max}} \textstyle\sum_k \gamma^k \stopgrad(c_k)\, r\big(\stopgrad(\hat\simstate_k),\, \gx_{0,k}\big),\\
\lossdec &= -\tfrac{1}{H_g r_{\max}} \textstyle\sum_k \gamma^k c_k\, r\big(\hat\simstate_k,\, \stopgrad(\gx_{0,k})\big).
\end{align}
The first part pulls the generated motion toward what the body did with it.
When the decoder absorbs a small violation, planting a sliding foot or spreading an instant stop over several steps, the executed motion is a performed motion close to the generated one, and this pull moves the generator toward the physical motion manifold.
The second part differentiates through the decoder.
Where the body returns the generated motion nearly unchanged, the executed states lie near the peak of the reward, and this gradient is small.
It matters where the body fails: a fall departs far from the generated motion, and the gradient through the survival weights tells the generator how to change its motion so that the body does not fall.
The same survival weights keep a fall from serving as the target of the pull.

A refinement addresses a limit of the round trip: the decoder does not return captured motion exactly either, and penalizing that residual would suppress the motions the decoder finds hard, including legitimate energetic ones, rather than repair them.
We therefore penalize only the round-trip error in excess of the data's own, a \emph{margin} set per window: each window carries its inertialized captured future $\pose^*$, executed by the decoder from the same state, and $\lossrt$ is replaced by $\max\big(0,\, \lossrt(\gx_0) - \lossrt(\pose^*)\big)$.
On locomotion, the target of the pull comes from the learned dynamics, whose mean error against MuJoCo after 15 control steps (0.25\,s), when it is started every second from the simulated states of our system on the fast route at its first training seed, is 0.13\,cm in the body positions relative to the root and 0.24\,cm in the root position.
The round trip scores the training sample, with dropout active.

\begin{algorithm}[t]
\caption{Closed-loop training.}
\label{alg:training}
\SetKwInOut{Input}{Input}
\Input{captured motion $\dataset$ with conditions; randomly initialized $\wm_\psi$, $\pol_\phi$, $V$, $\gen_\theta$}
\While{not done}{
  \tcp{1. collect}
  simulate the characters with $\pol_\phi$: most execute clips from $\dataset$, a fraction executes the motion of $\gen_\theta$ (deployment rollouts); store transitions in the replay buffer\;
  \tcp{2. learned dynamics}
  update $\wm_\psi$ on multi-step windows from the buffer\;
  \tcp{3. policy}
  update $\pol_\phi$ by maximizing Eq.~\eqref{eq:imagined} through $\wm_\psi$; fit $V$\;
  \tcp{4. generator}
  sample windows from $\dataset$ and $\dataset_{\mathrm{sim}}$ (physical histories)\;
  update $\gen_\theta$ with Eq.~\eqref{eq:ours} through $\hat\decoder_{\phi,\psi}$, with $\pol_\phi$ and $\wm_\psi$ frozen\;
}
\end{algorithm}

\paragraph{Fidelity objective}
The fidelity objective scores the same executed states against the inertialized captured future,
\begin{equation}
\lossfid = -\frac{1}{H_g\, r_{\max}} \sum_{k=0}^{H_g-1} \gamma^k c_k\, r\big(\hat\simstate_k,\, \pose^*_k\big).
\label{eq:fid}
\end{equation}
Its gradient reaches $\theta$ only through the decoder.
It asks for generated motion that, once performed, reproduces the data, and such motion may differ from the data, for instance by anticipating the decoder's lag.
The fidelity objective serves the executed output and the round trip serves the kinematic one, and the two agree only when captured motion lies on the physical motion manifold.
When the data carry retargeting artifacts or the decoder lags, they pull apart, and $\beta$ sets the balance between a kinematic output that the decoder returns nearly unchanged and an executed output that matches the data.

\paragraph{Deployment rollouts}
The decoder must be accurate where the generator goes, yet a policy trained on captured motion alone never executes the generator's motion.
As DReCon and CLoSD train their tracking policies on the output of a kinematic planner~\cite{bergamin2019drecon,tevet2025closd}, we run a quarter of the simulated characters as they would be executed at run time: every three frames, the generator, with its weights averaged exponentially over training, produces new motion from the last $\nbhist$ simulated frames under the condition of the task (on locomotion, random routes and joystick commands), and the policy follows it.
Their transitions enter the replay buffer, so that the learned dynamics and the policy learn the generator's distribution, including its failures.
For the same reason, a quarter of the policy's imagined batch tracks the generator's motion instead of captured clips.
Unlike in DReCon and CLoSD, the generator is trained in the same loop, and these transitions also train the dynamics model through which it learns.

\subsection{Training loop}
\label{sec:framework:single}

Algorithm~\ref{alg:training} summarizes training.
On locomotion, all networks start from random initialization and train concurrently in one run.
Physical histories are used from the start, since they need only the policy executing captured clips; the decoder objectives and deployment rollouts need a policy that can track, so they enter at iteration 10k rather than in a separate fine-tuning stage, the decoder objectives ramped in over the next 30k iterations and the deployment rollouts at full share.
We simulate 4096 characters and train for 200k iterations on a single GPU.
Pre-trained networks enter the same loop, as on rough terrain, where the generator and the decoder both start pre-trained; where only the generator is pre-trained, physical histories are ramped in as well, so that it does not learn to continue from the falls of an untrained policy.
The loop keeps this scale: the characters are simulated on the GPU beside the networks, and the generator learns through the learned dynamics over a short horizon, from one denoising evaluation per window.
Each network trains on the other's changing output, so the loop is a moving target, and the tracker's recipe clips its critic.

\subsection{Running without a simulator}
\label{sec:framework:inference}

At run time the trained networks serve in two ways of equal standing, and neither needs a simulator.
Used alone, the generator with averaged weights is a kinematic model: every three frames (0.1\,s), it produces new motion from its own last $\nbhist$ frames and the current condition, and the motion is shown as it is.
Consecutive outputs share time-aligned diffusion noise and are stitched with a two-frame cross-fade, which avoids a discontinuity at every step.
Together with its physical decoder, the generator forms a fully neural character: the policy follows the generated motion at 60\,Hz, the learned dynamics $\wm_\psi$ advances the body in place of the simulator, and the generator continues from the executed history.
The same decoder can also execute the motion in MuJoCo~\cite{todorov2012mujoco} on the CPU.
Both run in real time on a laptop CPU, and the locomotion controller follows scripted steering without a late frame (Section~\ref{sec:eval:cost}).

\section{Mathematical Characterization of the Generator's Optimum}
\label{sec:analysis}

For a given policy and learned dynamics, the optimum of the generator's objective is a proximal map that moves generated motion toward the physical motion manifold only as far as the round trip demands.
This optimum is what the generator's objective asks of it for the decoder at hand; how the three networks reach it in the course of training lies outside the result.
We derive this characterization and verify it on a body whose executable set is known, with the proofs in the supplementary material.

\subsection{The optimum as a proximal map}
\label{sec:framework:theory}

Let $\mathcal{E}(\simstate)$ be the set of motions that the body can perform over the $H_g$ steps of the round trip from the simulation state $\simstate$ of a window.
With the normalized shortfall of the imitation return as the distance $\dist$ of Section~\ref{sec:prelim}, the round-trip error $e(\pose) = \dist(\rtrip(\pose), \pose)$, written $\hat e(\pose)$ through the learned dynamics, is the objective of Equation~\eqref{eq:rt} up to a constant.
With a scale $\eta$ on the margin of Section~\ref{sec:framework:through}, which uses $\eta = 1$, a generated motion $\gx$ is penalized by $\max\big(0,\, \hat e(\gx) - \eta\,\hat e(\pose^*)\big)$, which vanishes on the \emph{tolerance set} $\mathcal{F}_\eta = \{\pose : \hat e(\pose) \le \eta\,\hat e(\pose^*)\}$: the physical motion manifold $\manifold_\decoder$ of Section~\ref{sec:prelim} for the decoder in training, with its tolerance $\varepsilon = \eta\,\hat e(\pose^*)$ fixed per window by the round-trip error of the captured future $\pose^*$; by the bound of Section~\ref{sec:prelim}, the motions of $\mathcal{F}_\eta$ lie within $\eta\,\hat e(\pose^*)$ of $\mathcal{E}(\simstate)$, up to the learned dynamics' error.

Let $\boldsymbol y$ be the noisy input of the last denoising step, the only one that the round trip differentiates, with the density $q_{\mathrm{gen}}$ under sampling and $q_{\mathrm{data}}$ under the noising of the data, $\gx(\boldsymbol y)$ its output, $\bar\pose(\boldsymbol y)$ the posterior mean of the captured future, $\Psi$ the penalty averaged over the captured futures of the context and the observation noise, and $p_0$ and $p_{\mathrm{rt}}$ the shares of the last step and the round trip's windows in the pose objective.
We assume that (i) the last step is free at every input and window; (ii) the earlier steps are optimal for the pose objective, which fixes $q_{\mathrm{gen}}$; (iii) the policy and the learned dynamics are given, as Algorithm~\ref{alg:training} holds them during every step of the generator; (iv) the pose loss is quadratic about $\bar\pose(\boldsymbol y)$ in a metric $\boldsymbol Q$; and (v) $\beta = 1$, $\lambda$ is constant, and conflicting gradients are not projected.

\begin{proposition}
\label{prop:prox}
Under (i)--(v), every minimizer of Equation~\eqref{eq:ours} over the last denoising step satisfies, for almost every $\boldsymbol y$,
\begin{equation}
\gx(\boldsymbol y) \in \argmin_{\pose}\; \norm{\pose - \bar\pose(\boldsymbol y)}_{\boldsymbol Q}^2 + \kappa(\boldsymbol y)\, \Psi(\pose),
\label{eq:prox}
\end{equation}
with $\kappa = \lambda\, q_{\mathrm{gen}} / (p_0\, p_{\mathrm{rt}}\, q_{\mathrm{data}})$.
\end{proposition}

\begin{corollary}
\label{cor:prox}
For a noiseless round trip, (a) a sample whose posterior mean lies in the tolerance set of every captured future of its context is left unchanged, and (b) for $\eta \ge 1$, a context with a single captured future is a fixed point, executable or not.
\end{corollary}

With the earlier steps fixed, the objective is an integral over $\boldsymbol y$ of $p_0\, p_{\mathrm{rt}}\, q_{\mathrm{data}} \norm{\gx - \bar\pose}_{\boldsymbol Q}^2 + \lambda\, q_{\mathrm{gen}}\, \Psi(\gx)$, which a free last step minimizes input by input.
Co-training thus composes the posterior mean of kinematic generation and the penalty of physical tracking into a proximal map, an amortized counterpart of projecting each sample onto physics during sampling~\cite{yuan2023physdiff} that transports samples rather than reweighting them.
This characterizes the generator's optimum, not the convergence of training, and its target, the tolerance set of the decoder in training, contains for $\eta \ge 1$ the captured future even where the body cannot perform it: the generator is matched to its decoder, so Section~\ref{sec:res:attribution} measures how far its gain carries to other trackers.
Assumption (v) idealizes an implementation where the projection of conflicting gradients is active on 23.5\,\% of the generator's optimizer steps late in training on locomotion.

\subsection{Verification on a system with a known executable set}
\label{sec:res:toy}

We test these predictions on a body whose executable set is known exactly: a point mass on a line, driven by an actuator that saturates at unit acceleration, so a window of future positions with constant acceleration $A$ is executable exactly when $|A| \le 1$.
A small diffusion generator learns such windows in the loop of Algorithm~\ref{alg:training}, with a learned policy, learned dynamics, and the fixed weight on the round trip that the characterization assumes, and we compare the acceleration $\hat A$ of its windows at three training seeds with predictions fixed in writing before any result of the registered runs was opened.

\begin{figure}[t]
\centering
\includegraphics[width=\columnwidth]{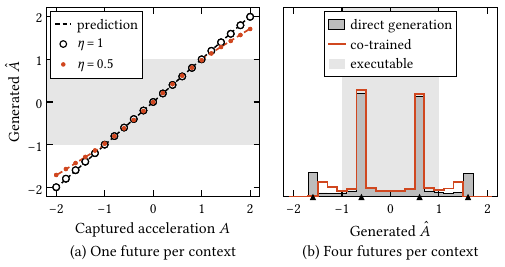}
\caption{The toy system with its generator co-trained; shading marks executable motion. (a) One captured future per context: generated against captured acceleration at three training seeds, which overlap, with the predictions of Corollary~\ref{cor:prox} as dashed lines; beyond $|A| = 1$, the prediction for $\eta = 0.5$, from the convex case in the supplementary material, is the boundary of the tolerance set, $|\hat A| = 1 + (|A| - 1)/\sqrt{2}$. (b) Four captured futures per context (triangles) at $\eta = 1$: histograms of $\hat A$ over three training seeds, direct generation in gray.}
\label{fig:toy}
\end{figure}

With a single captured future per context, Corollary~\ref{cor:prox} predicts that executable futures stay in place and, for $\eta \ge 1$, infeasible ones as well, since their own round-trip error sets a tolerance that admits them; at $\eta = 0.5$, the convex case of Proposition~\ref{prop:prox} (supplementary material) places the infeasible futures on the boundary of the tolerance set instead, the smallest change into it.
With four futures per context, two of them infeasible, Proposition~\ref{prop:prox} predicts that the infeasible ones move inward even at the method's scale $\eta = 1$, because the executable futures of the same context leave almost no tolerance, and that they are moved rather than reweighted.
Figure~\ref{fig:toy} bears out every prediction: the generated accelerations follow the predicted lines, and the infeasible classes of the four-future data move inward, close to the predicted position, while every class keeps nearly its share under direct generation.
An independent review, completed before any result of the registered runs was opened, found two errors in the predictions for the four-future data, one of them the omission of the ratio $q_{\mathrm{gen}}/q_{\mathrm{data}}$ from $\kappa$, and they were corrected then.
All 54 governing checks of the corrected predictions pass, with the learned round trip and with an exact one; as first written, the predictions fail 24 of the 165 checks of the original registration, all on the four-future data, where the exact round trip lies within 0.024 of the corrected prediction and 0.07 to 0.09 from the same prediction without the ratio (supplementary material).

A policy short of the body's capability, whose command we clamp to 0.7 while the actuator still reaches 1, bears out the same predictions with 0.7 in place of 1 in all 57 checks of a separate registration at three training seeds: at $\eta = 1$ a single captured future stays within 0.010 of its place even where the body can perform it and the policy cannot, whereas at $\eta = 0$ such a future at $|A| = 1$ shrinks to 0.77, against the predicted 0.76, and with four futures per context the outermost 22\,\% of samples move to a mean $|\hat A|$ of 1.02 to 1.03, against 1.18 to 1.19 with the full policy and 1.46 under direct generation (supplementary material).
Where the margin leaves no tolerance, physics thus constrains motion more than the body requires, because the pull follows the policy's bound rather than the body's, and the margin does not shield a future whose context also holds futures the policy can execute; a policy that errs inside its own executable set remains untested, since the clamped policy is still nearly exact there.
On the full system, whose executable set is unknown, two predictions carry over: on rough terrain, our generator departs most from direct generation where the plans of direct generation are least performable, more than a control trained as long without the body, and on flat ground, a tracking policy trained on captured motion alone follows two-second windows of its motion about 3\,\% more closely in root-relative distance than those of direct generation.

\begin{figure*}[t]
\centering
\includegraphics[width=\textwidth]{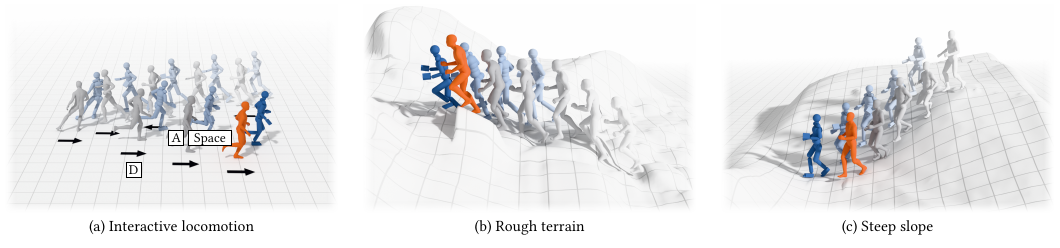}
\caption{Our character executed in MuJoCo on the two core tasks, without inverse kinematics or other repair: skinned kinematic bodies (orange) beside the simulated bodies that perform them (blue), earlier poses paler. (a)~Interactive locomotion: a sprint reversed at full speed; arrows and keys show the steering input, and later poses are moved toward the viewer. (b)~Rough terrain and (c)~a steep slope: the ground in front of the bodies is lowered by up to 0.91\,m to keep the feet in view.}
\label{fig:core}
\end{figure*}

\section{Experiments}
\label{sec:results}

We establish the advantage of \name on the two tasks that test its claim, that training in the loop advances both the generator and its tracker: interactive locomotion on flat ground, with an autoregressive diffusion generator in the style of CAMDM~\cite{camdm}, and locomotion on rough terrain, with the phase-functioned network of PFNN~\cite{pfnn} (Figure~\ref{fig:core}).
Each task is measured on both sides of the loop: its generator alone, shown without simulation, and its executed system.
We begin with the executed system as a whole, where its lead in falls is largest, and benchmark it against published systems and against generate-then-track (Section~\ref{sec:res:character}); the generator alone follows (Section~\ref{sec:eval:h1}), and crossing generators with trackers locates the gain (Section~\ref{sec:res:attribution}).

\subsection{Tasks and protocol}
\label{sec:eval:setup}
\label{sec:eval:protocol}
\label{sec:eval:judges}

\paragraph{Tasks}
\label{sec:res:loco}
On interactive locomotion, the user steers the character through a desired path and facing direction.
The generator trains with the full loop on the 12 locomotion segments of LAFAN1~\cite{harveyRobustMotionInbetweening2020,holden2024lafan1resolved} used by ControlOperator~\cite{gou2025control}, 43 minutes, and is tested on a one-minute route~\cite{shi2025motionpersona} and on random command routes with unseen seeds, the \emph{test routes}; random command routes with further seeds serve as \emph{validation routes}, and the 40-s \emph{fast route} sprints at 5\,m/s into an abrupt stop and turns by $135^\circ$ while running.
On rough terrain, $\gen_{\mathrm{kin}}$ is our implementation of PFNN~\cite{pfnn} on its data, retargeted onto the Geno character, and matches the released PFNN on its demo maps and new procedural maps.
Its loop starts from pre-trained networks rather than from scratch, the generator from $\gen_{\mathrm{kin}}$ at its first training seed and the tracker from a policy trained on PFNN's captured clips. Systems are executed in MuJoCo along a one-minute route on PFNN's four demo maps, three of which also supply terrain patches for training, and on new ground: four unseen maps and twelve fresh and twelve test-set procedural maps.

\paragraph{Systems}
Every generator of a task shares the architecture and data of direct generation. The tables compare:
\begin{itemize}
\item \textbf{Direct generation, $\gen_{\mathrm{kin}}$}: the kinematic baseline, trained on captured motion alone.
\item \textbf{Ours, kinematic}: the generator trained in our loop but run alone, continuing from its own output without the physical decoder or a simulator.
\item \textbf{Ours, in MuJoCo} and \textbf{Ours, with $\wm_\psi$}: our generator executed by our physical decoder, in the simulator or in the learned dynamics as a fully neural character.
\item \textbf{Generate-then-track (GtT)}: $\gen_{\mathrm{kin}}$ executed by a tracker trained on captured motion alone.
\item \textbf{Frozen-generator system}, an ablation in the manner of DReCon~\cite{bergamin2019drecon} and CLoSD~\cite{tevet2025closd}: $\gen_{\mathrm{kin}}$ stays fixed while its tracker, $\pol_{\mathrm{fix}}$, trains in our loop, otherwise unchanged and for as many iterations, on captured motion and on deployment rollouts of that generator.
\item \textbf{PhysDiff-style}, on locomotion only: our implementation of the projection of PhysDiff during sampling~\cite{yuan2023physdiff}, which replaces a late denoising estimate of each plan by its execution under the tracker of generate-then-track, the tracker that then also executes the motion.
\item \textbf{Mocap, round trip}: captured motion executed by our decoder on its own clips, the reference for execution.
\end{itemize}
We call $\pol_{\mathrm{fix}}$ and the tracker of generate-then-track the \emph{trackers trained apart}.
Section~\ref{sec:res:closd} further compares with three published systems: CLoSD~\cite{tevet2025closd}, ControlVAE~\cite{yao2022controlvae}, and PACER~\cite{rempeluo2023tracepace}.

\begin{figure*}[t]
\centering
\includegraphics[width=\textwidth]{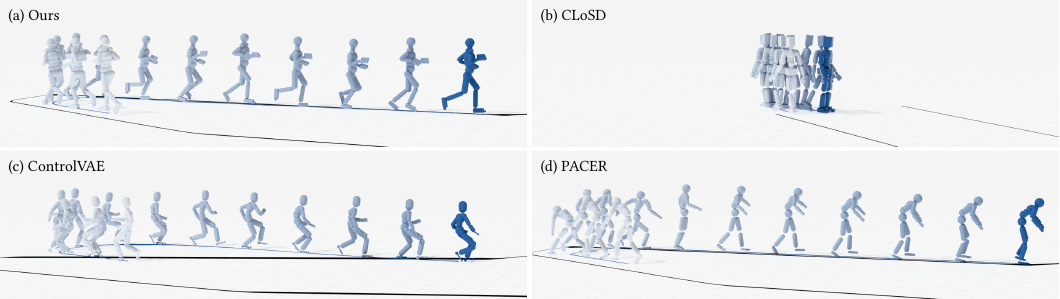}
\caption{Ours~(a) against CLoSD~(b), ControlVAE~(c), and PACER~(d) on the first benchmark route, each executed with its own simulated body, posed from the logged states of its benchmark cell, and drawn alike. Bodies are shown every 0.5\,s from 10 to 16\,s, earlier ones paler; the black line is the commanded route near the character and the blue line the executed pelvis path in this window.}
\label{fig:benchcmp}
\end{figure*}

\paragraph{Measures}
Our tables report four groups of measures, each defined in full in the supplementary material.
\textbf{Task} is measured by the \emph{path error} (Path, cm), over every window of 0.33\,s the distance between the root displacement and the commanded displacement.
\textbf{Performability} is measured by the \emph{residual force} ($F_{\mathrm{res}}$, \% of body weight) of Equation~\eqref{eq:residual} and by the \emph{falls} per minute (Fall) and \emph{tracking error} (Err., cm) of an independent tracking policy.
\textbf{Artifacts} are \emph{foot sliding} (Sliding, cm/s), the horizontal speed of a toe joint while it lies below its contact height, 4.3\,cm on Geno; \emph{floor penetration} (Pen., \%), the share of frames with a body more than 2\,cm below the ground; and \emph{floating} (Float, \%), the share of frames off the ground for longer than a ballistic flight would last.
\textbf{Quality} is measured by \emph{motion energy} (Energy, J/kg), the kinetic energy per unit mass, and \emph{diversity} (Div., cm), the average distance between samples for the same condition and history, so that no measure above improves merely because motion becomes slower or more uniform.

Our decoder cannot judge a generator that is trained through it, so the primary judge involves no controller.
The linear momentum $\boldsymbol p_t$ and the angular momentum $\boldsymbol k_t$ of the body about its center of mass $\boldsymbol c_t$ change only through gravity and contact, never through the actuators, and the \emph{residual wrench} is the part of this change that neither can supply,
\begin{equation}
\begin{pmatrix} \boldsymbol f_t \\ \boldsymbol n_t \end{pmatrix}
= \begin{pmatrix} \dot{\boldsymbol p}_t \\ \dot{\boldsymbol k}_t \end{pmatrix}
- \begin{pmatrix} m\boldsymbol g \\ \boldsymbol 0 \end{pmatrix}
- \sum_{i \in \mathcal C_t} \begin{pmatrix} \boldsymbol\lambda_i \\ (\boldsymbol r_i - \boldsymbol c_t) \times \boldsymbol\lambda_i \end{pmatrix},
\label{eq:residual}
\end{equation}
where $m$ is the body mass and $\mathcal C_t$ are the points $\boldsymbol r_i$ of collision shapes within 3\,cm of the ground, whose contact forces $\boldsymbol\lambda_i$ minimize the residual within friction pyramids.
We report the residual force $\|\boldsymbol f_t\| / (m\|\boldsymbol g\|)$ and torque $\|\boldsymbol n_t\| / (m\|\boldsymbol g\|\,\ell)$ in percent of body weight, with $\ell$ the standing height of the collision model.

The residual wrench cannot tell whether a body with limited actuators keeps its balance over time, so our second judge is a tracking policy, $\pol_{\mathrm{ind}}$, trained by the recipe of prior work~\cite{liao2026supermimic} on captured motion alone and executed in MuJoCo, not in the learned dynamics through which our generator was trained.
It judges the generator alone by its falls per minute, with reset after each fall, and by its tracking error, the mean distance between the executed and the kinematic bodies before a fall; on locomotion, it is the tracker of generate-then-track.
Under this judge, the generator runs alone and its motion never responds to the body, whereas an executed system replans from the body's state every 0.1\,s.

\begin{table}[t]
\centering
\footnotesize
\setlength{\tabcolsep}{3pt}
\caption{Comparison with other published systems, each with its own body, simulator, and controller, driven by the same command and scored on the benchmark routes up to the first fall.}
\label{tab:bench}
\begin{tabular*}{\columnwidth}{@{\extracolsep{\fill}}lcccccc@{}}
\toprule
\multicolumn{1}{@{}l}{Flat ground} & Fall\,$\downarrow$ & Deliv.\,$\uparrow$ & Cover.\,$\uparrow$ & Path\,$\downarrow$ & Dist.\,$\downarrow$ & Latency \\
& /min & \% & \% & cm & $\ell$ & s \\
\midrule
CLoSD~\cite{tevet2025closd} & 0.043 & 12.2 & 14.0 & 64.5 & 8.19 & 1.300 \\
ControlVAE~\cite{yao2022controlvae} & 0.637 & 79.7 & 57.2 & 30.0 & 1.15 & 0.489 \\
PACER~\cite{rempeluo2023tracepace} & 1 & \textbf{92.3} & 8.5 & \textbf{11.9} & \textbf{0.11} & -- \\
\midrule
Ours & \textbf{0.009} & 85.8 & \textbf{89.9} & 19.3 & 0.89 & 0.378 \\
\bottomrule
\end{tabular*}

\vspace{4pt}
\begin{tabular*}{\columnwidth}{@{\extracolsep{\fill}}lcccc@{}}
\toprule
\multicolumn{1}{@{}l}{Rough terrain} & \multicolumn{4}{c}{Upright through the minute\,$\uparrow$ (\%)} \\
\cmidrule{2-5}
& Demo & Unseen & Fresh & Test set \\
\midrule
PACER~\cite{rempeluo2023tracepace} & 20.6 & 36.3 & 37.2 & 46.2 \\
\midrule
Ours & \textbf{61.5} & \textbf{56.1} & \textbf{57.7} & \textbf{65.8} \\
\bottomrule
\end{tabular*}
\end{table}

\paragraph{Statistics}
Every locomotion generator is trained with three seeds and every executed system on rough terrain with two, each reported at its final checkpoint; on rough terrain, the generator-alone control trained for as many further updates has one.
On locomotion, executed motion runs without reset after a fall, and the benchmark of Section~\ref{sec:res:closd} scores it up to the first fall; on rough terrain, a fallen character is reset onto the route.
Differences are paired, with 95\% confidence intervals from a bootstrap; on locomotion, these exclude the variation between training seeds, which for the path error is as large as their half-width or larger.
The comparisons with generate-then-track away from the data use one training seed per system unless stated otherwise.
The primary metric of each task, on locomotion the path error over windows of 0.33\,s, and motion energy and diversity each have a non-inferiority bound of twice its noise floor, the larger spread of direct generation across training or evaluation seeds; on locomotion, these bounds are 1.26\,cm, 0.23\,J/kg, and 0.040\,cm; a difference stays within it when its confidence interval does not extend beyond it in the unfavorable direction.

\subsection{The whole system}
\label{sec:res:closd}
\label{sec:res:bench}
\label{sec:eval:other}
\label{sec:eval:h2}
\label{sec:res:character}

We first benchmark our executed locomotion character against three published systems that each generate motion for a simulated body.
ControlVAE~\cite{yao2022controlvae} steers a generative controller, trained through learned dynamics, with a task policy over its latent skills; PACER~\cite{rempeluo2023tracepace} follows commanded paths with a policy trained against an adversarial motion prior~\cite{peng2021amp}; CLoSD~\cite{tevet2025closd} executes the plans of a diffusion planner with a tracking policy. We retrain them with their official code on our data and on our joystick command interface.
In the benchmark of Table~\ref{tab:bench}, every system keeps its own body, simulator, and controller and receives the same joystick command, a velocity setpoint and a facing direction at 60\,Hz, never future positions of the route, and every retrained system learns from our data retargeted to its body.
Each runs for a minute on three random command routes whose speeds stay within those of the training data, the \emph{benchmark routes}, with 64 characters under each of three evaluation seeds, in a world scaled by the leg length of its body; a character is scored until its first fall, judged relative to its own pelvis height, and is neither reset nor stopped for leaving the route.
On rough terrain, PACER, whose official code trains on terrain, runs with ours on the four sets of maps, and Table~\ref{tab:bench} counts the characters that stay upright through the minute.
Since the official code of ControlVAE and CLoSD has no setting for terrain, they compare on flat ground only.

\begin{table}[t]
\centering
\footnotesize
\setlength{\tabcolsep}{3pt}
\caption{Systems that share our data, body, and simulator, each tracker executing the motion of its own generator: on interactive locomotion, the benchmark routes, three training seeds each, scored up to the first fall, with the mocap round trip, the reference, on its own 12 captured segments; on rough terrain, two training seeds pooled.}
\label{tab:executed}
\label{tab:terrain}
\begin{tabular*}{\columnwidth}{@{\extracolsep{\fill}}lccccc@{}}
\toprule
& \multicolumn{5}{c}{Interactive locomotion} \\
\cmidrule{2-6}
System & Path\,$\downarrow$ & $F_{\mathrm{res}}$ & Fall\,$\downarrow$ & Sliding\,$\downarrow$ & Energy \\
& cm & \%\,BW & /min & cm/s & J/kg \\
\midrule
Mocap, round trip & -- & 0.04 & 0.000 & 21 & 1.6 \\
Generate-then-track & 25.4 & 0.12 & 0.132 & \textbf{29} & 2.8 \\
PhysDiff-style & 25.3 & 0.12 & 0.220 & \textbf{29} & 2.8 \\
Frozen-generator system & 20.8 & 0.11 & 0.082 & 32 & 3.0 \\
Ours, with $\wm_\psi$ & \textbf{19.1} & 0.60 & \textbf{0.002} & 34 & 2.8 \\
Ours, in MuJoCo & 19.3 & 0.08 & 0.009 & 35 & 2.8 \\
\bottomrule
\end{tabular*}

\vspace{4pt}
\begin{tabular*}{\columnwidth}{@{\extracolsep{\fill}}lcccc@{}}
\toprule
& \multicolumn{4}{c}{Rough terrain, Fall\,$\downarrow$ (/min, with reset)} \\
\cmidrule{2-5}
System & Demo & Unseen & Fresh & Test set \\
\midrule
Generate-then-track & 0.96 & 2.31 & 2.21 & 1.59 \\
Frozen-generator system & 0.90 & 1.87 & 1.79 & 1.38 \\
Ours, in MuJoCo & \textbf{0.61} & \textbf{1.21} & \textbf{0.90} & \textbf{0.61} \\
\bottomrule
\end{tabular*}
\end{table}

\begin{figure}[t]
\centering
\includegraphics[width=\columnwidth]{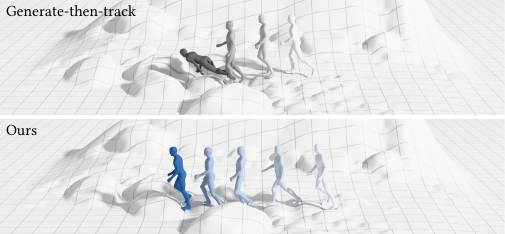}
\caption{Generate-then-track (top) and our character (bottom) on PFNN's cliff demo map, from the same start under the same command, with poses 0.8\,s apart: generate-then-track falls at 14.5\,s, whereas our character walks on without a fall in its 60\,s episode. }
\label{fig:terrainfall}
\end{figure}

Beside the falls per minute, Table~\ref{tab:bench} measures how closely each system carries out the command: the commanded progress it delivers while upright (Deliv.), the share of the route it passes within one stature before its first fall (Cover.), its path error over windows of 0.33\,s (Path), its mean distance to the commanded position while upright, in statures (Dist.), and, descriptively, the delay that best aligns its velocity with the commanded one (Latency).
As shown in Table~\ref{tab:bench} and Figure~\ref{fig:benchcmp}, ours falls least of all systems and covers most of the route.
ControlVAE falls 0.637 times per minute against 0.009 for ours, so 36.3 against 99.1\,\% of the characters stay upright through the minute, and even before it falls, it carries out the command less closely on every measure.
PACER falls in every episode on flat ground, after 2.7\,s on average, and so covers only 8.5\,\% of the route, although it follows the command more closely than ours until it falls; on rough terrain, 20.6 to 46.2\,\% of its characters stay upright through the minute across the four sets of maps, against 56.1 to 65.8\,\% of ours.
CLoSD, driven by the same command, delivers only 12.2\,\% of the commanded progress and covers 14.0\,\% of the route.

Systems that share our data, body, and simulator isolate what training both networks in one loop adds; in Table~\ref{tab:executed}, each tracker executes the motion of its own generator in MuJoCo, with captured motion executed by our decoder as the reference.
Our character falls less often than generate-then-track on both tasks: an order of magnitude less on the benchmark routes, 0.009 against 0.132 times per minute (95\% interval of the difference 0.10 to 0.14), and less on every set of rough-terrain maps (Figure~\ref{fig:terrainfall}).
On locomotion, it also follows the commanded path more closely, 19.3 against 25.4\,cm, while its feet slide faster; on rough terrain, its feet slide less, and its path error stays within 0.5\,cm of that of generate-then-track on the demo and unseen maps and rises by up to 0.4\,cm on the fresh and test-set maps.
Projection during sampling does not close this gap: the PhysDiff-style system falls more often than generate-then-track at every training seed and departs as far from the commanded path.

\begin{figure}[t]
\centering
\includegraphics[width=\columnwidth]{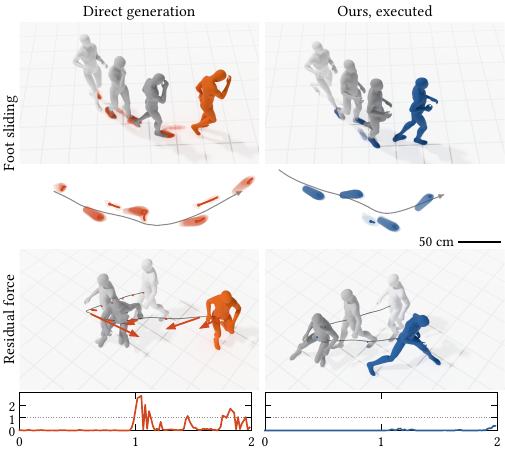}
\caption{Each row over a different 2-s window of the test routes. Top: each planted foot as a long exposure, a print where it stays in place and a smear where it slides; within this window the feet slide at 51 and 14\,cm/s. Bottom: the residual force as arrows at the center of mass, 1\,m per body weight, each averaged over 1/6\,s, and beneath it its magnitude in body weights against time in seconds, the dotted line marking one body weight; its mean within this window is 30.1 and 1.9\,\% of body weight.}
\label{fig:skate}
\end{figure}

\begin{table*}[t]
\centering
\footnotesize
\setlength{\tabcolsep}{3.5pt}
\setlength{\aboverulesep}{0pt}\setlength{\belowrulesep}{0pt}\renewcommand{\arraystretch}{1.15}
\caption{The generator alone, without simulation; rough terrain on PFNN's demo maps, ours at its first training seed. Mocap: the captured training clips. Repaired: direct generation after full-strength foot locking and ground clamping. }
\label{tab:h1}
\begin{tabular*}{\textwidth}{@{\extracolsep{\fill}}lcccccccc@{\hspace{10pt}}|cccc@{}}
\toprule
& \multicolumn{8}{c@{\hspace{10pt}}|}{Interactive locomotion} & \multicolumn{4}{c}{Rough terrain} \\
\cmidrule(lr){2-9}\cmidrule(l){10-13}
& Task & \multicolumn{3}{c}{Performability} & \multicolumn{2}{c}{Artifacts} & \multicolumn{2}{c@{\hspace{10pt}}|}{Quality} & Task & Perf. & \multicolumn{2}{c}{Artifacts} \\
\cmidrule(lr){2-2}\cmidrule(lr){3-5}\cmidrule(lr){6-7}\cmidrule(lr){8-9}\cmidrule(lr){10-10}\cmidrule(lr){11-11}\cmidrule(l){12-13}
System & Path\,$\downarrow$ & $F_{\mathrm{res}}$\,$\downarrow$ & Fall\,$\downarrow$ & Err.\,$\downarrow$ & Sliding\,$\downarrow$ & Pen.\,$\downarrow$ & Energy & Div.\,$\uparrow$ & Path\,$\downarrow$ & $F_{\mathrm{res}}$\,$\downarrow$ & Sliding\,$\downarrow$ & Float\,$\downarrow$ \\
& cm & \%\,BW & /min & cm & cm/s & \% & J/kg & cm & cm & \%\,BW & cm/s & \% \\
\midrule
Mocap & -- & 2.9 & 0.00 & 1.70 & 10 & 0.6 & 1.7 & -- & -- & -- & -- & -- \\
Direct generation, $\gen_{\mathrm{kin}}$ & 6.8 & 12.0 & 1.18 & 4.81 & 46 & 4.4 & 3.3 & 1.03 & 13.0 & 2.79 & 44.0 & 0.36 \\
$\gen_{\mathrm{kin}}$ + physical histories & 7.0 & 12.5 & 1.17 & 4.83 & 43 & 3.6 & 3.3 & 1.07 & -- & -- & -- & -- \\
$\gen_{\mathrm{kin}}$ + artifact losses & 7.5 & 11.7 & 1.23 & 4.83 & 40 & 4.2 & 3.2 & 1.03 & -- & -- & -- & -- \\
$\gen_{\mathrm{kin}}$ + residual loss &\textbf{6.4} & 12.2 & 1.22 & 4.84 & 48 & 4.1 & 3.3 & 1.10 & -- & -- & -- & -- \\
Direct generation, repaired & 6.8 & 16.6 & 1.42 & 4.81 & \textbf{12} & \textbf{0.0} & 3.3 & 1.07 & -- & -- & -- & -- \\
$\gen_{\mathrm{kin}}$ + further updates & -- & -- & -- & -- & -- & -- & -- & -- & 12.7 & 1.76 & \textbf{39.5} & 0.17 \\
\midrule
Ours, kinematic & 7.9 & \textbf{10.4} & \textbf{1.01} & \textbf{4.63} & 40 & 2.6 & 3.3 & \textbf{1.12} & \textbf{12.5} & \textbf{1.53} & 40.3 & \textbf{0.09} \\
\bottomrule
\end{tabular*}
\end{table*}

\paragraph{Difference between execution in MuJoCo and in the learned dynamics}
The two rows of ours in Table~\ref{tab:executed} execute our generator with its physical decoder in MuJoCo and with the learned dynamics $\wm_\psi$ in place of the simulator, the latter a fully neural character that runs in real time on a laptop CPU.
Both agree in path error and differ little in falls, but motion advanced by $\wm_\psi$ is physical only as far as the model is accurate: its error leaves a residual force of 0.60 against 0.08\,\% of body weight in MuJoCo.
We find no sign that the generator exploits this error: on flat ground, its round-trip error through $\wm_\psi$ lies within 0.041\,cm of that in MuJoCo at every training seed, below twice its noise floor, 0.139\,cm.
Figure~\ref{fig:skate} sets the kinematic output of direct generation beside our executed character under the same command, in windows at the 90th percentile of the paired differences: the planted feet of direct generation slide where those of the character stay in place, and its abrupt reversal demands a residual force of nearly three body weights.

\paragraph{Does the gain hold away from the data?}
On locomotion, harder conditions do not change the order in falls.
On random command routes with sharp turns and without the speed cap of the benchmark routes, at one training seed, generate-then-track falls 0.304 times per minute against 0.043 for ours, with a path error of 32.4 against 24.8\,cm; and over a five-minute run, 91\,\% of our characters stay upright against 43\,\%, over three training seeds.
On the test-set terrain maps, pooled over both training seeds, 66\,\% of our characters complete the minute without a fall, against 52\,\% and 50\,\% for generate-then-track and the frozen-generator system.
On the step maps of this set, ours falls 1.21 times per minute against 3.17 and 2.66, and 33\,\% of its characters never fall against 6 and 10\,\%, a split found there and confirmed on the fresh maps (1.79 against 4.40 and 3.49), while on slope maps ours and generate-then-track rarely fall.

\subsection{The generator}
\label{sec:eval:h1}
\label{sec:eval:ablation}
\label{sec:eval:practices}
\label{sec:eval:mechanisms}

Table~\ref{tab:h1} compares our generator, run alone, with direct generation and with controls that each bring physics to direct generation by another route than our loop.
$\gen_{\mathrm{kin}}$ + physical histories trains in our loop from histories the body has performed but receives no gradient through the decoder ($\lambda = 0$); $\gen_{\mathrm{kin}}$ + artifact losses penalizes foot sliding, ground penetration, and floating on its output~\cite{mdm,tseng2023edge,tripathi2024humos}; $\gen_{\mathrm{kin}}$ + residual loss penalizes the residual wrench of Equation~\eqref{eq:residual} directly; and the repaired motion applies foot locking and ground clamping after generation~\cite{kovar2002footskate,starke2019neural}.
On rough terrain, $\gen_{\mathrm{kin}}$ + further updates trains direct generation without the body for as many updates as our loop adds.

As shown in Table~\ref{tab:h1}, our generator alone is physically more plausible than direct generation on interactive locomotion: it requires 1.65\,\% of body weight less residual force (95\% interval 1.40 to 1.86), and the independent policy tracks it 0.18\,cm more closely (0.11 to 0.27) and falls on it less often, 1.01 against 1.18 times per minute.
Of ten further physical readings, eight favor ours with intervals that exclude zero when pooled over the three pairs of training seeds, and none favors direct generation (supplementary material).
The cost is kinematic: its path error rises by 1.11\,cm (0.91 to 1.30), an interval that ends just beyond its non-inferiority bound of 1.26\,cm, while motion energy and diversity stay within theirs; executed, it follows the commanded path more closely than generate-then-track.

On rough terrain, where the loop fine-tunes a pre-trained $\gen_{\mathrm{kin}}$, the gain is smaller but remains: beyond the drop from 2.79 to 1.76\,\% of body weight that further training alone achieves, the loop lowers the residual force by another 0.23\,\% of body weight, to 1.53\,\% (0.11 to 0.35), and its output follows the path more closely and floats less than both, at 12.5 against 12.7 and 13.0\,cm and 0.09 against 0.17 and 0.36\,\%, while its feet slide at 40.3\,cm/s, against 39.5 after further training alone and 44.0 for $\gen_{\mathrm{kin}}$.
Against further training alone, pooled over the demo and test-set maps rather than on the demo maps of the table, the 99th percentile of the residual force over frames falls by a relative 31.2 and 17.9\,\% at the two training seeds, beside 8.5 and 4.4\,\% for its 90th percentile and 13.5 and 5.9\,\% for its mean.

\paragraph{Compared with post-processing and physical losses}
As shown in Table~\ref{tab:h1}, physics added to direct generation on locomotion, as a loss on its output or as a repair after it, does not approach the gain of our loop in residual force.
The artifact losses match our sliding but leave 1.32\,\% of body weight more residual force (95\% interval 1.14 to 1.49), and the residual loss does not lower it at all; on the output of either loss, the independent policy tracks less closely and falls more often than on ours.
Repairing the motion after generation removes its sliding and penetration but raises its residual force from 12.0 to 16.6\,\% of body weight.
Nor does the training schedule explain the gain: trained on the step schedule of ours, direct generation keeps its mean residual wrench, so the gain comes from the body.

\begin{table}[t]
\centering
\footnotesize
\setlength{\tabcolsep}{3pt}
\caption{Ablations of the loop on the locomotion test routes, each with three training seeds: the generator alone, judged as in Table~\ref{tab:h1}, with the independent policy reset after each fall. The last row gives twice the noise floor of each metric, the spread of our training seeds or, for sliding, of evaluation seeds of direct generation.}
\label{tab:ablation}
\begin{tabular*}{\columnwidth}{@{\extracolsep{\fill}}lccccccc@{}}
\toprule
& Task & \multicolumn{2}{c}{Perf.} & \multicolumn{2}{c}{Artifacts} & \multicolumn{2}{c}{Quality} \\
\cmidrule(lr){2-2}\cmidrule(lr){3-4}\cmidrule(lr){5-6}\cmidrule(l){7-8}
Variant & Path\,$\downarrow$ & $F_{\mathrm{res}}$\,$\downarrow$ & Fall\,$\downarrow$ & Sliding\,$\downarrow$ & Pen.\,$\downarrow$ & Energy & Div.\,$\uparrow$ \\
& cm & \%\,BW & /min & cm/s & \% & J/kg & cm \\
\midrule
Ours & 7.9 & 10.4 & 1.01 & 40 & 2.6 & 3.3 & 1.12 \\
$\losspull$ only & 7.6 & 10.0 & 2.85 & 40 & \textbf{1.4} & 3.2 & 1.04 \\
$\lossdec$ only & 7.9 & 19.5 & 2.45 & 63 & 9.0 & 3.3 & \textbf{2.26} \\
w/o decoder objectives & \textbf{7.0} & 12.5 & 1.17 & 43 & 3.6 & 3.3 & 1.07 \\
w/o margin & 9.3 & \textbf{7.5} & \textbf{0.51} & 41 & 9.8 & 3.2 & 1.12 \\
w/o physical histories & 7.6 & 9.5 & 0.72 & 42 & 3.4 & 3.1 & 1.01 \\
w/o deployment rollouts & 8.1 & 10.8 & 0.83 & \textbf{39} & 3.1 & 3.4 & 1.16 \\
pre-train, then fine-tune & 7.4 & 11.1 & 1.27 & 43 & 2.7 & 3.4 & 0.92 \\
\midrule
\emph{Twice the noise floor} & 0.56 & 0.43 & 0.187 & 0.9 & 0.81 & 0.05 & 0.075 \\
\bottomrule
\end{tabular*}
\end{table}

\paragraph{What in the loop improves the generator?}
As shown in Table~\ref{tab:ablation}, the gain in residual force stems from the round trip, and only both of its parts together keep the falls of the independent policy low.
Without the round trip ($\lambda = 0$), the loop lowers sliding and penetration but not the residual force, which ours lowers by a further 2.13\,\% of body weight (95\% interval 1.85 to 2.35).
The pull $\losspull$ alone, an online self-distillation akin to Morph~\cite{li2025morph}, reaches the residual force of the full objective, yet the independent policy falls on its output nearly three times as often, while the differentiation through the decoder $\lossdec$ alone degrades every measure of performability.
The other parts protect what the residual force alone does not measure.
Without the margin, the round trip also penalizes the decoder's own error on captured motion and lowers the residual force and the falls further, at a cost in path error and floor penetration in line with Section~\ref{sec:analysis}; without physical histories, the motion loses energy and diversity, and without deployment rollouts, the executed character strays further from the commanded path on the fast route, 8.7 against 5.7\,cm.
At equal compute, pre-training $\gen_{\mathrm{kin}}$ and fine-tuning it in the loop leaves more residual force, falls, and sliding and less diversity than training in the loop from the start.

\subsection{What carries the gain}
\label{sec:res:attribution}

Both the executed character and its generator alone gain from the loop, so the system's gain could rest on either network; freezing the generator and crossing generators with trackers separates the two.

\paragraph{Why train the generator as well?}
As shown in Table~\ref{tab:executed}, the frozen-generator system, which differs from ours only in that its generator does not train, already removes part of the falls of generate-then-track on the benchmark routes, 0.082 against 0.132 times per minute. And co-training the generator and the tracker adds more to the gain: 0.009 against 0.082 times per minute with every interval excluding zero.
Ours also follows the path more closely at every training seed, 19.3 against 20.8\,cm, by less than the spread of the frozen-generator system's training seeds.
On rough terrain, co-training lowers falls on every set of maps, by 0.30 times per minute on the demo maps (0.17 to 0.43) and by 0.77 on the test-set maps (0.49 to 1.06), and shortens the path error on these two sets by 1.07\,cm (0.38 to 1.84) and 1.75\,cm (1.13 to 2.35).
On random command routes without the speed cap, at one training seed, ours also falls less often and follows the path more closely (Table~\ref{tab:cross}b).

\begin{table}[t]
\centering
\footnotesize
\setlength{\tabcolsep}{3pt}
\caption{Generators crossed with trackers, executed in MuJoCo. (a)~Falls per minute, two training seeds pooled. (b)~One training seed, on the fast route and on random command routes without the speed cap of the benchmark routes: falls per minute and path error (cm). GtT: the tracker of generate-then-track; bold: best value in each column, ties included.}
\label{tab:cross}
\begin{tabular*}{\columnwidth}{@{\extracolsep{\fill}}llcccc@{}}
\toprule
\multicolumn{2}{@{}l}{(a) Rough terrain} & \multicolumn{4}{c}{Fall\,$\downarrow$} \\
\cmidrule{3-6}
Generator & Tracker & Demo & Unseen & Fresh & Test set \\
\midrule
$\gen_{\mathrm{kin}}$ & GtT & 0.96 & 2.31 & 2.21 & 1.59 \\
$\gen_{\mathrm{kin}}$ & $\pol_{\mathrm{fix}}$ & 0.90 & 1.87 & 1.79 & 1.38 \\
Ours & GtT & 0.81 & 1.69 & 1.65 & 1.35 \\
Ours & $\pol_{\mathrm{fix}}$ & 0.85 & 1.56 & 1.42 & 1.29 \\
Ours & Ours & \textbf{0.61} & \textbf{1.21} & \textbf{0.90} & \textbf{0.61} \\
\bottomrule
\end{tabular*}

\begin{tabular*}{\columnwidth}{@{\extracolsep{\fill}}llcccc@{}}
\toprule
\multicolumn{2}{@{}l}{(b) Flat ground} & \multicolumn{2}{c}{Fast route} & \multicolumn{2}{c}{Uncapped routes} \\
\cmidrule{3-4}\cmidrule{5-6}
Generator & Tracker & Fall\,$\downarrow$ & Path\,$\downarrow$ & Fall\,$\downarrow$ & Path\,$\downarrow$ \\
\midrule
$\gen_{\mathrm{kin}}$ & $\pol_{\mathrm{fix}}$ & \textbf{0.000} & 6.4 & 0.056 & 29.1 \\
$\gen_{\mathrm{kin}}$ & Ours & 1.414 & 12.3 & 0.858 & 27.1 \\
Ours & $\pol_{\mathrm{fix}}$ & \textbf{0.000} & 8.9 & 0.068 & 28.9 \\
Ours & Ours & \textbf{0.000} & \textbf{5.7} & \textbf{0.043} & \textbf{24.8} \\
\bottomrule
\end{tabular*}
\end{table}

\begin{figure}[t]
\centering
\includegraphics[width=\columnwidth]{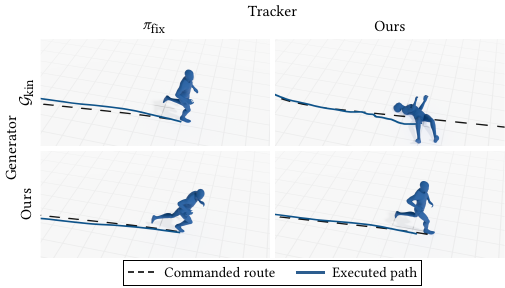}
\caption{Generators crossed with trackers on the fast route of flat-ground locomotion, one training seed each, in MuJoCo; top left is the frozen-generator system. Each cell shows the same character at the same instant after a sharp turn, on a floor grid of 0.5\,m.}
\label{fig:cross}
\end{figure}

\begin{figure*}[t]
\centering
\includegraphics[width=\textwidth]{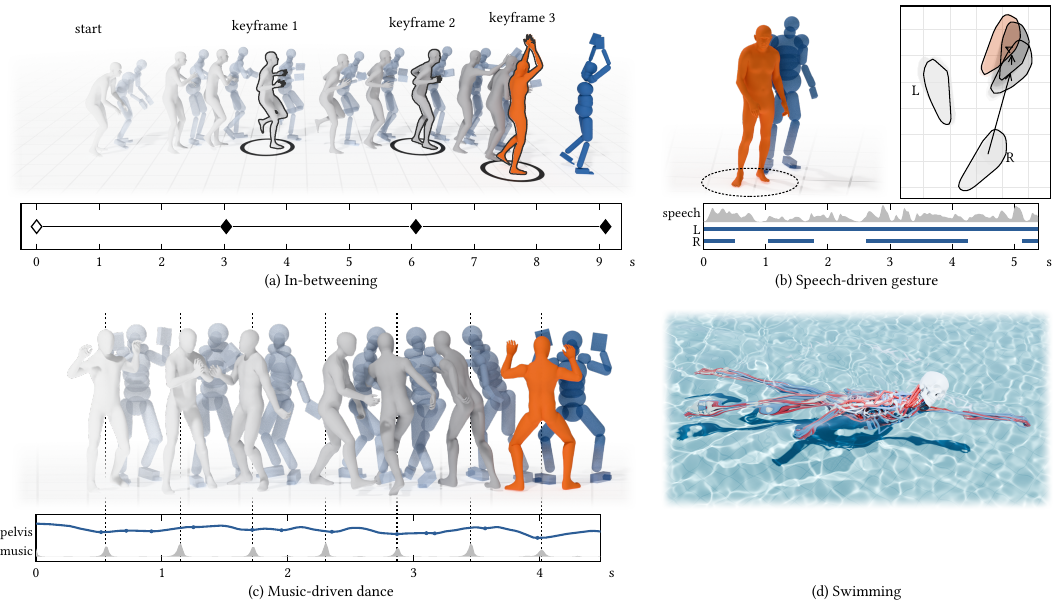}
\caption{Our executed character in four applications, without repair: (a)~motion in-betweening, (b)~speech-driven gesture, (c)~music-driven dance, and (d)~swimming with a musculoskeletal body. Each pose is a skinned body beside its simulated one, earlier poses paler. Black and gray mark the input, namely keyframes about 3\,s apart, the speech envelope, and the beat activation of the music with its beats dashed, while blue tracks are measured on the simulated body: the stance of each foot in (b) and the pelvis height with its minima in (c). The inset of (b) shows the footprints from above on a 10\,cm grid, where the planted feet move by at most 1.75\,cm and the arrow marks a step of 35\,cm; red muscles in (d) are active.}
\label{fig:apps}
\end{figure*}

\paragraph{Which network carries the gain?}
Table~\ref{tab:cross} and Figure~\ref{fig:cross} execute generators with trackers other than their own, so that trackers are compared on the motion of the same generator and generators under the same tracker.
On rough terrain, both networks contribute to the gain: by either tracker trained apart, our generator is executed with fewer falls than $\gen_{\mathrm{kin}}$ on every set of maps, on the test-set maps 1.35 against 1.59 times per minute by the tracker of generate-then-track and 1.29 against 1.38 by $\pol_{\mathrm{fix}}$, and our tracker executes it with fewer falls still on every set, 0.61 times per minute on the test-set maps, less than half of what either tracker trained apart leaves.
On flat ground, by contrast, at one training seed, each tracker executes the generator it was trained with best on the fast route: at least 60 of our 64 characters fall when our tracker executes $\gen_{\mathrm{kin}}$, and $\pol_{\mathrm{fix}}$ follows the path of our generator less closely than that of $\gen_{\mathrm{kin}}$, 8.9 against 6.4\,cm, so the gain there rests on the pairing of generator and tracker rather than on either network alone.

\begin{table}[t]
\centering
\footnotesize
\caption{Run time of the locomotion controller in ms per call (mean) on a laptop (Apple M3 Max) and a desktop (Intel Core Ultra 7 265F, RTX 5080), timed with an earlier checkpoint of the same architecture; the GPU column times each network alone on the same inputs. The loop runs up to four steps ahead of the display, which absorbs the generator's sampling every 100\,ms; over 60\,s of scripted steering no frame was late.}
\label{tab:runtime}
\setlength{\tabcolsep}{4pt}
\begin{tabular}{@{}lccc@{}}
\toprule
& Laptop CPU & Desktop CPU & Desktop GPU \\
\midrule
Generator sample & 13.8--16.4 & 14.2--14.4 & 3.8 \\
Policy & 0.72 & 1.10 & 0.31 \\
Learned dynamics & 1.80 & 2.12 & 0.14 \\
MuJoCo, four substeps & 0.34 & 0.36 & -- \\
\midrule
\multicolumn{4}{@{}l}{\emph{Mean cost per 60\,Hz step (headroom against 16.7\,ms)}} \\
Generator alone & 4.2 (4.0$\times$) & 4.0 (4.2$\times$) & -- \\
With learned dynamics & 6.5 (2.6$\times$) & 7.7 (2.2$\times$) & -- \\
With MuJoCo & 5.1 (3.2$\times$) & 5.9 (2.8$\times$) & -- \\
\bottomrule
\end{tabular}
\end{table}

\subsection{Cost}

On interactive locomotion, training in the loop takes 4.6 times as long as training direct generation, 43.4 against 9.4 GPU-hours on an RTX 4090, the latter extrapolated from a timed run of 3,000 iterations, and the trained controller runs well within real time (Table~\ref{tab:runtime}).
\label{sec:eval:cost}
Ours first reaches the final path error of $\gen_{\mathrm{kin}}$ on the validation routes after 1.4 GPU-hours, at 10k iterations, and from 30k iterations on, its path error stays above that of $\gen_{\mathrm{kin}}$.
GPU memory shared with simulation limits the size of the generator, and in-betweening on all of BONES-SEED required four GPUs.

\begin{table*}[t]
\centering
\footnotesize
\setlength{\tabcolsep}{3pt}
\caption{In-betweening, gesture, and dance: the generator alone and the executed systems, with the units and notation of Table~\ref{tab:h1}, bold per group except for the mocap round trip, a reference, and the residual force of executed motion, which is not ranked. }
\label{tab:apps}
\begin{tabular}{@{}lcccccccccccccccc@{}}
\toprule
& \multicolumn{6}{c}{Motion in-betweening} & \multicolumn{5}{c}{Speech-driven gesture} & \multicolumn{5}{c}{Music-driven dance} \\
\cmidrule(lr){2-7}\cmidrule(lr){8-12}\cmidrule(l){13-17}
System & L2P\,$\downarrow$ & Reach\,$\downarrow$ & $F_{\mathrm{res}}$\,$\downarrow$ & Fall\,$\downarrow$ & Sliding\,$\downarrow$ & Energy & FGD\,$\downarrow$ & $F_{\mathrm{res}}$\,$\downarrow$ & Fall\,$\downarrow$ & Sliding\,$\downarrow$ & Energy & FID$_k$\,$\downarrow$ & $F_{\mathrm{res}}$\,$\downarrow$ & Fall\,$\downarrow$ & Sliding\,$\downarrow$ & Energy \\
\midrule
\multicolumn{17}{@{}l}{\emph{Generator alone}} \\
Direct generation, $\gen_{\mathrm{kin}}$ & \textbf{8.45} & -- & 1.63 & \textbf{0.112} & \textbf{15.2} & 0.2291 & 0.525 & 0.43 & -- & 17.7 & 0.0261 & 79 & 1.36 & -- & \textbf{19} & 0.23 \\
Ours, kinematic & 8.61 & -- & \textbf{1.62} & 0.116 & 15.5 & 0.2272 & \textbf{0.507} & \textbf{0.31} & -- & \textbf{17.1} & 0.0247 & \textbf{78} & \textbf{1.23} & -- & 22 & 0.24 \\
\addlinespace
\multicolumn{17}{@{}l}{\emph{Executed}} \\
Mocap, round trip & 5.03 & 5.38 & $<$0.01 & 0.058 & 12.0 & 0.2645 & 0.037 & $<$0.01 & 0.00 & 6.5 & 0.0284 & 35 & 0.01 & 0.0 & 23 & 0.27 \\
Generate-then-track & 13.62 & 9.69 & $<$0.01 & 0.117 & \textbf{11.2} & 0.2205 & \textbf{0.556} & $<$0.01 & \textbf{0.00} & \textbf{7.1} & 0.0229 & 84 & 0.01 & \textbf{0.0} & \textbf{18} & 0.21 \\
Ours, with $\wm_\psi$ & 11.75 & 6.28 & 0.01 & \textbf{0.069} & 13.0 & 0.2295 & 0.571 & $<$0.01 & \textbf{0.00} & 8.5 & 0.0248 & 98 & 0.12 & 0.1 & 19 & 0.22 \\
Ours, in MuJoCo & \textbf{11.66} & \textbf{6.11} & $<$0.01 & 0.073 & 12.9 & 0.2296 & 0.570 & $<$0.01 & \textbf{0.00} & 8.5 & 0.0248 & \textbf{83} & 0.01 & 0.1 & \textbf{18} & 0.22 \\
\bottomrule
\end{tabular}
\end{table*}

\section{Scalability and Bounds}
\label{sec:applications}

The two core tasks establish the advantage of \name; the four applications below test how far the same loop scales.
They carry it to other generators, conditions, and bodies and mark its bounds, from conditions that leave the motion open to precise pose-level control (Figure~\ref{fig:apps} and Table~\ref{tab:apps}).
Each instance adapts the loop to its generator, condition, and body and uses the parts of the loop that this setting admits; the supplementary material lists these parts and details the adaptations and the control runs that motivate them.
Every gesture and dance generator and our in-betweening generator are trained with one training seed; direct generation on in-betweening has two.
In-betweening is measured in cm by L2P, the mean global position error of the bodies over a transition, and by Reach, the root position error when the target is reached.
Gesture is measured by FGD, the Fr\'echet distance to captured gesture in the features of a motion autoencoder~\cite{liu2024emage}, and dance by FID$_k$, the Fr\'echet distance of kinetic features~\cite{Li_2021_ICCV}.

\subsection{Applications}

\paragraph{Motion in-betweening}
\label{sec:app:between}
Our flow-matching generator~\cite{lipman2023flow}, trained on 257 hours of BONES-SEED~\cite{bonesseed2026} for a SOMA body~\cite{saito2026soma}, plans each 90-frame transition at once.
When a keyframe is moved, a purely kinematic generator often reaches it by nudging the body toward it, and the feet glide over the ground.
Our character cannot take this shortcut: it walks to every keyframe on its own feet, each step one that the body actually takes, and arrives balanced (Figure~\ref{fig:apps}a); it falls less often and lands closer to its keyframes than under generate-then-track.

\paragraph{Speech-driven gesture}
\label{sec:app:gesture}
On BEAT2~\cite{liu2024emage} with an SMPL-X body~\cite{SMPL-X:2019}, the feet are the hard part: speakers shuffle in small steps in which the foot barely lifts and creeps along the floor.
Foot IK and similar clean-up need to know when a foot is down, so they can hardly repair such contact after generation.
Our executed speaker instead shifts its weight and takes real steps, and its feet slide nearly as little as those of captured motion executed by the same decoder (Figure~\ref{fig:apps}b).

\paragraph{Music-driven dance}
\label{sec:app:dance}
On dance, the loop trains LDA~\cite{alexanderson2023listen}, an established generator, on Motorica~\cite{alexanderson2023listen,Transflower} with its network, loss, and sampler unchanged.
Our executed dancer keeps the style and energy of the generated dance while every movement becomes one that the body can perform (Figure~\ref{fig:apps}c).

\paragraph{Swimming with a musculoskeletal body}
\label{sec:res:swim}
Swimming adds an environment that pushes back: the water carries and drags the body according to how it moves.
Here the policy drives the 694 muscles of MS-Human-700~\cite{zuo2024mshuman700} through a reduced hydrodynamic model, and the generator learns four captured strokes~\cite{labiomep2023swimming} under commands for stroke, rate, and turning.
When the commands change, our swimmers keep following their motion (Figure~\ref{fig:apps}d), whereas under generate-then-track many swimmers drift away from theirs, every backstroke swimmer among them.

\subsection{Limitations of the loop}

\label{sec:eval:shrink}
The loop has limitations, and where they appear marks its bounds.

\paragraph{Physics is not magic}
Physics removes sliding, floating, and penetration, but physical motion is not always natural or expressive motion: an artistic performance can ask more than the body can perform, and the generator then tempers its amplitude, as on locomotion without the commanded path, where the round trip lowers the motion energy by 0.28\,J/kg against 0.04\,J/kg with the full condition.
How to balance the two remains an open question.
Nor is the loop magic: its gain is clear only where the motion must finally be performed by a body.

\paragraph{Exact constraints}
A keyframe fixes an exact pose, which conflicts with the pull toward motion that the body has performed and which the error of tracking can miss.
Executed, even captured transitions miss the target root position by 5.38\,cm, and ours by 6.11\,cm, and the L2P of ours rises from 8.61\,cm alone to 11.66\,cm executed.

\paragraph{Interaction with objects}
Our characters touch only the ground, flat or a static rigid heightfield, so the loop does not yet extend to interaction with objects, such as grasping and manipulation with the hands.
Whether such motion is performable rests on contact, friction, and the dynamics of the objects as much as on the body, which lies beyond the focus of this work.

\section{Conclusion}
\label{sec:discussion}

For a decade, motion generators have learned to reproduce captured poses, and in published systems, wherever a tracking policy executed their motion, the two were trained apart.
\name trains the generator through the body instead, toward the physical motion manifold, while its tracker learns through the same learned dynamics in the same loop.
Closed in training, this loop advances both networks: drawn by the round trip, the generator becomes physically more plausible than one trained directly while remaining purely kinematic, its tracker executes its motion with fewer falls than trackers trained apart execute theirs, and together they form a fully neural character that needs no simulator at run time.
A scene condition and a decoder that covers its contacts would admit objects, and since the decoder comes from humanoid robot control~\cite{liao2026supermimic}, the same loop could train generators for robots, and new conditions such as text enter through the generator alone.
We will release all code, the trained networks, and the simulated characters built from data.
We hope that the body becomes a standard part of how motion generators are trained.

\bibliographystyle{ACM-Reference-Format}
\bibliography{main.bib}

\end{document}